\documentclass[12pt,a4paper]{article}

\usepackage[T1]{fontenc}
\usepackage{lmodern}
\usepackage[margin=1in]{geometry}
\usepackage{amsmath,amssymb,amsthm,mathtools}
\usepackage{microtype}
\usepackage{xcolor}
\newtheorem{proposition}{Proposition}

\usepackage[round,authoryear]{natbib}
\usepackage{setspace}
\usepackage[hidelinks]{hyperref}

\allowdisplaybreaks

\newtheorem{theorem}{Theorem}
\newtheorem{lemma}{Lemma}
\theoremstyle{definition}
\newtheorem{definition}{Definition}
\newtheorem{example}{Example}

\newcommand{\R}{\mathbb{R}}
\newcommand{\E}{\mathbb{E}}
\newcommand{\Pp}{\mathbb{P}}
\newcommand{\FI}{\mathrm{FI}}
\newcommand{\Rev}{\operatorname{Rev}}
\newcommand{\dd}{\,\mathrm{d}}

\title{When Is Posted Pricing Optimal\\
for Selling Information?}
\author{Keita Kuwahara\thanks{
Graduate School of Economics, The University of Tokyo, 7-3-1, Hongo, Bunkyo-ku, Tokyo 113-0033, Japan. 
Email: \href{mailto:kuke0303@g.ecc.u-tokyo.ac.jp}{kuke0303@g.ecc.u-tokyo.ac.jp}.
} \and Konan Shimizu\thanks{
Faculty of Economics, Keio University, 2-15-45 Mita, Minato-ku, Tokyo 108-8345, Japan.
Email: \href{mailto:shimizu-konan@keio.jp}{shimizu-konan@keio.jp}.
} \and Ayano Yago\thanks{
Department of Economics, New York University, 19 West 4th Street, New York, NY 10012, U.S.A.
Email: \href{mailto:ayano.yago@nyu.edu}{ayano.yago@nyu.edu}.
}}
\date{December 2, 2026}

\begin{document}

\onehalfspacing

\maketitle

\begin{abstract}
We study when selling full information at a single posted price maximizes revenue for a monopolistic seller facing a buyer with privately known beliefs and payoffs. We derive two families of integral inequalities for verifying posted-price optimality. The first rules out revenue gains from attracting nonbuyers with cheaper partial information, and the second rules out gains from screening existing buyers by varying information quality and prices. We show that these conditions are jointly necessary and sufficient for posted pricing to be optimal among all menus of information products. Checking these two conditions separately also rules out profitable menus that combine both forms of screening. We also provide a distributional sufficient condition for optimality that is easier to check.
\end{abstract}

\newpage

\section{Introduction}\label{sec:introduction}
Information is widely traded as an economic good. Firms purchase consumer data to improve marketing decisions, and investors purchase financial data to determine their investment choices under uncertainty. In practice, many information products are sold at posted prices, with buyers paying a stated fee for a report or verification result. Examples include authenticity checks for collectibles,\footnote{\url{https://www.psacard.com/services/autographauthentication}} vehicle history reports such as CARFAX,\footnote{\url{https://www.carfax.com/vehicle-history-reports/}} and home inspection reports.\footnote{\url{https://www.homeinspector.org/for-consumers/what-is-a-home-inspection/}} Buyers use these reports and verification results to assess an item's authenticity, history, or condition before making a decision. These markets motivate the question of when a seller can maximize revenue by offering information at a single posted price.

This paper studies the optimal sale of information when the buyer has multidimensional private information. The buyer privately knows her prior belief about the payoff-relevant state and the payoff functions associated with her available actions. A
monopolistic seller offers a menu of experiments and corresponding transfers without observing the buyer's prior or payoffs.

We represent each buyer type by a vector of probability-weighted opportunity losses. For each state and action, we calculate the payoff loss relative to a statewise optimal action, weighted by the buyer's prior probability of that state. This vector summarizes the buyer's preferences over all experiments: the value of an experiment equals the reduction in the minimum expected loss that its signals make possible. In particular, the value of full information is the minimum expected loss when the buyer acts using only her prior. This representation combines belief and payoff heterogeneity in a finite-dimensional type and preserves the seller's attainable revenue.

Our first result gives two families of integral inequalities for verifying whether selling full information at a given posted price is revenue optimal. We show that these conditions are jointly necessary and sufficient for optimality among all menus of information products. The first condition rules out revenue gains from attracting nonbuyers with cheaper partial information, and the second rules out gains from screening existing buyers by varying information quality and prices. The characterization therefore allows the two sources of profitable screening to be assessed separately. Once both conditions hold, they also rule out profitable menus that simultaneously attract nonbuyers and screen existing buyers.

For example, consider a buyer who must predict a binary state. If the value of correct prediction and her prior are independently uniform, full information is worth the expected loss from predicting the more likely state without further information. It is therefore more valuable when the stakes are larger or the buyer is less certain which state will occur.

A seller might try to attract buyers with low stakes or confident priors by offering cheaper partial information. Yet this option is also available to existing buyers, who may switch away from full information. The seller might instead charge more for full information while offering a cheaper, noisier experiment to retain other existing buyers. At a given prior, higher stakes increase the value of every experiment in the same proportion, so the cheaper option also constrains what can be charged to buyers with high stakes. For these independent uniform distributions, both conditions of our characterization hold at every optimal full-information price. The seller therefore cannot increase revenue by offering a menu that simultaneously attracts nonbuyers and screens existing buyers.

Our second result provides a sufficient condition stated directly in terms of the type distribution that is easier to check and intuitive. For buyers with a positive value of full information, we first normalize the loss vector by that value. If the conditional distribution of this normalized vector is nonincreasing in the positive value of full information, in the multivariate first-order stochastic order, then an optimal full-information posted price is revenue optimal among all feasible mechanisms. Intuitively, under this condition, the ratio of the value of any given partial-information experiment to the value of full information tends to be higher for buyers who value full information more. A cheaper experiment intended to attract buyers with a low value of full information can therefore also appeal to those with a high value, limiting the price the seller can charge the latter for full information. Under this condition, the trade-off prevents any menu of experiments from earning more than selling full information alone at its optimal price.

\subsection{Literature Review}\label{subsec:literature-review}
This paper contributes first to the literature on selling information.
Early contributions by \citet{admati1986monopolistic} and
\citet{admati1990direct} study a monopolistic seller of financial information
and show how noise and the mode of sale affect the value and profitability of
information in a market with multiple traders. \citet{babaioff2012optimal}
allow both the seller and the buyer to have correlated private signals.
In our model, the seller commits to a menu before observing the state.
Transfers depend only on the buyer's report. The screening problem arises
because both the buyer's prior and her payoff function are private.

\citet{bergemann2018design} characterize optimal menus of experiments
when the buyer's type is her prior belief, and \citet{bergemann2022selling}
derive performance and menu-size bounds in general finite environments.
\citet{hoxha2026pricing} studies project-specific experiments under a common
prior and shows that a single price for full information is optimal when
information spillovers across projects are perfect. We study posted-price
optimality when the buyer's prior and payoff function both vary privately.

\citet{bergemann2022selling} also analyze a binary-state setting with fixed payoffs and the buyer's privately known prior, using a virtual-value approach that does not require $\mathbf0\in\operatorname{aff}(X)$ for the induced loss support. Our revenue representation requires this condition to recover payments from utility changes when loss vectors are scaled; see Appendix~\ref{app:revenue}.

Other work studies the computation and application of optimal information
mechanisms. \citet{cai2021sell} provide algorithms for computing
revenue-optimal menus of experiments and extend the analysis to settings with
multiple buyers. \citet{yang2022selling} characterizes how a data broker
optimally sells market segmentations to a producer with private production
cost. In a related model with the direction of trade reversed,
\citet{ichihashi2025data} study a designer who provides additional information
to a seller whose belief about a buyer's value is private. Similarly,
\citet{pham2025disclosure} studies a seller who jointly chooses product prices
and information disclosure when the buyer's prior about the product's match
quality is private. These papers emphasize computation or applications in
which information facilitates
a subsequent transaction. We instead identify conditions for selling full information at a single price to be optimal under multi-dimensional private information.

Our paper is also related to the literature on
multi-dimensional screening
(\citet{armstrong1996multiproduct} and \citet{rochet1998ironing}).
\citet{pavlov2011optimal} characterizes optimal
mechanisms for selling two goods in environments with substitutable or
additively valued goods. Our work is different from these papers in the sense that the outside option is type-dependent, which makes it difficult to simply extend their results.

Our characterization builds on the transformed-revenue approach of \citet{daskalakis2017strong}, who characterize optimal mechanisms for a multiple-good monopolist using a signed measure and stochastic dominance. In their additive-goods model, a fixed allocation's value is linear in the buyer's valuations, and incentive-compatible indirect utilities are convex. In our setting, experiment values are generally nonlinear in the loss vector, and utility net of the outside option need not be convex. We derive a corresponding revenue identity and formulate integral inequalities over $c$-concave function classes determined by the values and residual decision losses of feasible experiments.

Our stochastic sufficient condition is related to \citet{haghpanah2021bundling}, who establish pure-bundling optimality when relative bundle values are stochastically nondecreasing in the value of the grand bundle. Their model has finitely many deterministic bundles but allows arbitrary menus of lotteries over them. In our setting, feasible experiments form a continuum even with finite states and actions, and experiment values are generally nonlinear in signal probabilities. We use their monotone-coupling argument with full information playing the role of the grand bundle. We then apply their ratio-monotonicity result to finite collections of experiments and pass to a limit to bound revenue for arbitrary experiment menus.

\citet{carroll2017robustness} studies multi-dimensional screening when the principal knows the marginal type distributions but does not know the joint distribution.
\citet{deb2024multidimensional} show that, under exchangeable priors, pure
bundling is robust to worst-case learning about valuations by the buyer.
\citet{frick2026multidimensional} show that, as the seller's information
about valuations becomes more precise, the revenue gaps to the first best
under pure bundling and the optimal mechanism shrink at the same rate.
In our model, the seller commits to the menu given the joint type distribution.

The remainder of the paper is organized as follows. Section~\ref{sec:model} presents the model. Section~\ref{sec:characterization} develops the two conditions for verifying posted-price optimality and illustrates the characterization with two examples. Section~\ref{sec:sufficient-condition} provides a more intuitive sufficient condition. Section~\ref{sec:conclusion} concludes.

\section{Model}\label{sec:model}

Let $\Omega:=\{1,\dots,|\Omega|\}$ and $A:=\{1,\dots,|A|\}$ be finite state and action sets. There is one buyer and one seller.
A buyer's type $\theta$ consists of a prior $\mu_\theta\in\Delta(\Omega)$ and a payoff function $u_\theta:\Omega\times A\to\R$.
We assume that there is a map $a^*:\Omega\to A$ such that
\begin{equation}
u_\theta(\omega,a^*(\omega))
\geq u_\theta(\omega,a)
\qquad
\text{for every $\theta$, $\omega$, and $a$.}
\label{eq:common-optimal-action}
\end{equation}
Thus, in each state there is an action that is optimal for every type.

The seller can sell arbitrary experiments. An experiment $\pi$ is a mapping from $\Omega$ to $\Delta(\mathcal S)$ for some finite signal set $\mathcal S$.

For a buyer of type $\theta$, the value of experiment $\pi$ relative to receiving no additional information is
\begin{equation}
V_\pi(\theta)
:=
\sum_{s\in\mathcal S}\max_{a\in A}\sum_{\omega\in\Omega}
\mu_\theta(\omega)\pi(s\mid\omega)u_\theta(\omega,a)
-
\max_{a\in A}\sum_{\omega\in\Omega}
\mu_\theta(\omega)u_\theta(\omega,a).
\label{eq:value-theta}
\end{equation}
The first term is the buyer's ex ante expected payoff when she chooses an optimal action after observing the signal from $\pi$. The second term is her maximum expected payoff using only her prior. Thus, $V_\pi(\theta)$ measures the gain from the experiment before deducting its price.

The timing of the game is as follows. The seller commits to a direct mechanism before the buyer's type and the state are realized.
The type is drawn, and the state is drawn according to the buyer's prior.
The buyer observes her type but not the state, while the seller observes the state.
The buyer reports a type and pays the assigned payment; the mechanism then generates a signal from the experiment assigned to her report, after which she chooses an action.
A direct mechanism assigns an experiment $\pi(\hat\theta)$ and a payment $t(\hat\theta)\in\mathbb{R}$ to each report $\hat\theta$.
Payments depend only on the report; the realized state, signal, and action are not contractible.
The buyer can always choose the no-information experiment at payment zero.
The seller chooses a measurable, incentive-compatible, and individually rational mechanism to maximize expected payment.

For each type, define the probability-weighted opportunity losses $x_\theta\in \mathbb{R}_+^{|\Omega|\times |A|}$ by
\begin{equation}
x_{\theta,\omega a}
:=
\mu_\theta(\omega)
\bigl[u_\theta(\omega,a^*(\omega))-u_\theta(\omega,a)\bigr]
\label{eq:regret-type}
\end{equation}
for each $\omega,a$.
For any vector $x\in \mathbb{R}_+^{|\Omega|\times |A|}$ and an experiment $\pi$, define
\begin{equation}
V_\pi(x)
:=
\min_{a\in A}\sum_{\omega\in\Omega}x_{\omega a}
-
\sum_{s\in\mathcal S}\min_{a\in A}\sum_{\omega\in\Omega}
\pi(s\mid\omega)x_{\omega a}.
\label{eq:value-x}
\end{equation}
The first term is the minimum expected loss when the buyer chooses an action using only her prior. The second term is the minimum expected loss when she can choose an action separately for each signal from $\pi$, averaged over the possible signals. Thus, $V_\pi(x)$ is the reduction in expected loss achieved through the experiment $\pi$.

Substitution of \eqref{eq:regret-type} into \eqref{eq:value-theta} gives $V_\pi(\theta)=V_\pi(x_\theta)$.
Distinct pairs of prior beliefs and payoff functions that induce the same loss vector assign the same value to every experiment. Thus, $x$ captures all type differences relevant to the seller's revenue-maximization problem.
Henceforth, we identify a type with $x$.\footnote{Appendix~\ref{app:reduction} shows that this reparameterization loses no revenue.}

Let $F$ denote the induced distribution of $x_\theta$, and let $X:=\operatorname{supp}F$.
The seller knows $F$.
We have
\[
X
\subseteq
\left\{
x\in\R_+^{|\Omega|\times |A|}:
x_{\omega a^*(\omega)}=0
\text{ for every }\omega
\right\}.
\]
The set on the right contains every $x_\theta$ by construction and is closed, so it also contains the support $X$.
We assume that $X$ is compact.

Under full information, the buyer can choose $a^*(\omega)$ in each state and incur zero loss. Hence, the value $V_{\FI}(x)$ of full information equals the minimum expected loss using only her prior:
\begin{equation}
V_{\FI}(x)
:=
\min_{a\in A}\sum_{\omega\in\Omega}x_{\omega a}
\label{eq:full-information-value}
\end{equation}
Note that $0\leq V_\pi(x)\leq V_{\FI}(x)$ for all $x\in X$.
A mechanism on $X$ assigns an experiment $\pi(x):\Omega \to \Delta(\mathcal{S})$ and a payment $t(x)\in\mathbb{R}$ to each $x\in X$. It is incentive compatible and individually rational if
\begin{align}
V_{\pi(x)}(x)-t(x)
&\geq V_{\pi(x')}(x)-t(x')
&&\text{for every }x,x'\in X,
\label{eq:ic}\\
V_{\pi(x)}(x)-t(x)
&\geq0
&&\text{for every }x\in X,
\label{eq:ir}
\end{align}
respectively.
The seller's problem is
\begin{equation}
\sup_{(\pi,t)\text{ satisfying \eqref{eq:ic}--\eqref{eq:ir}}}
\int_X t(x)\dd F(x).
\label{eq:seller-problem}
\end{equation}

As a simple benchmark, consider a posted price for full information. The seller offers only the full-information experiment at price $p$. We assign full information to types with $V_{\FI}(x)\geq p$, including those indifferent between purchase and the outside option. They pay $p$, and other types choose the outside option at zero. The induced mechanism is incentive compatible and individually rational.
The resulting revenue is
\begin{equation}
\rho(p)
:=
p\Pp[V_{\FI}(x)\geq p].
\label{eq:posted-revenue}
\end{equation}
Define $\mathcal{P}^*$ as
\[
\mathcal P^*:=\operatorname{argmax}_{p\in\R}\rho(p).
\]
Let $v:=V_{\FI}(x)$, $\underline v:=\min_{x\in X}V_{\FI}(x)$, and $\overline v:=\max_{x\in X}V_{\FI}(x).$
The weak tail $\Pp[v\geq p]$ is upper semicontinuous in $p$, so $\rho$ attains a maximum on $[0,\overline v]$. Prices below zero earn negative revenue, and prices above $\overline v$ earn zero. Hence $\mathcal P^*$ is nonempty.

\section{Characterization}\label{sec:characterization}
We now characterize when posted pricing of full information is revenue optimal. We first impose regularity conditions and construct a signed measure $\kappa_f$ based on the type distribution. We then decompose the full-information value into components associated with buyers and nonbuyers, which allows us to state the characterization in terms of $c$-concave functions.

For the characterization below, we impose the following additional regularity conditions.
Assume that $X$ is convex and that \(\mathbf 0\in\operatorname{aff}(X)\).
\footnote{For example, these conditions are satisfied if
\[
\operatorname{supp}(\mu_\theta,u_\theta)
=
M\times\prod_{(\omega,a)\in\Omega\times A}
[\underline u_{\omega a},\bar u_{\omega a}],
\]
where $M\subseteq\Delta(\Omega)$ is compact and convex and $\underline u_{\omega a}<\bar u_{\omega a}$ for every $(\omega,a)\in\Omega\times A$.}
Define
\[
\mathcal L:=\operatorname{aff}(X),
\qquad
d:=\dim\mathcal L.
\]
Then $\mathcal L$ is a linear subspace of $\mathbb R^{|\Omega|\times |A|}$, and $X$ has nonempty interior relative to $\mathcal L$ since $X$ is convex.
Assume that $F$ admits a density $f$ with respect to Lebesgue measure on $\mathcal L$, and that $f$ is the restriction to $X$ of a continuously differentiable function defined on an open neighborhood of $X$ relative to $\mathcal L$.
Thus $\int_X f(x)\dd x=1$.
We also assume that $\underline v<\overline v$, the distribution of $v$ is absolutely continuous, it has a continuous density on $(\underline v,\overline v)$, and that
\begin{equation}
\underline v\notin\mathcal P^*.
\label{eq:lower-endpoint}
\end{equation}
At price $\underline v$, every type purchases full information. Thus, \eqref{eq:lower-endpoint} rules out this price as optimal among full-information posted prices.
Then every $p\in\mathcal P^*$ lies strictly inside $(\underline v,\overline v)$; see Lemma~\ref{lem:interior-price} in the appendix for the details.

Set $X_0:=X\cup\{\mathbf 0\}$.
Let $\sigma_X$ denote $(d-1)$-dimensional Hausdorff measure on the boundary $\partial X$ relative to $\mathcal L$, and let $n_X(x)$ denote the outward unit normal to $X$ in $\mathcal L$, defined $\sigma_X$-almost everywhere on $\partial X$.
Define the finite signed Radon measure $\kappa_f$ on $X_0$ by
\begin{align}
\int_{X_0}\phi(x)\dd\kappa_f(x)
:={}&
\phi(\mathbf0)
+\int_{\partial X}\phi(x)f(x)x\cdot n_X(x)\dd\sigma_X(x)
\notag\\
&-
\int_X\phi(x)
\bigl[x\cdot\nabla_{\mathcal L} f(x)+(d+1)f(x)\bigr]\dd x
\label{eq:transformed-measure}
\end{align}
for every continuous $\phi:X_0\to\R$.
All geometric objects in \eqref{eq:transformed-measure} are relative to $\mathcal L$, equipped with the Frobenius inner product $x\cdot z=\sum_{\omega\in\Omega}\sum_{a\in A}x_{\omega a}z_{\omega a}$.
In other words, for every Borel set $Z\subseteq X_0$,
\begin{align}
\kappa_f(Z)
={}&\mathbf1_{\{\mathbf0\in Z\}}
+\int_{Z\cap\partial X}
f(x)x\cdot n_X(x)\dd\sigma_X(x)
\notag\\
&-\int_{Z\cap X}
\bigl[x\cdot\nabla_{\mathcal L}f(x)+(d+1)f(x)\bigr]\dd x.
\label{eq:transformed-measure-sets}
\end{align}

The measure $\kappa_f$ assigns signed weights determined by the type distribution through a mass at the origin, a boundary term, and a volume term on $X$. The unit mass at $\mathbf0$ makes its total mass zero: $\kappa_f(X_0)=0$.

The role of this measure is to express revenue as a linear functional of the buyer's indirect utility. Let $w(x)$ denote the buyer's maximal utility net of payment from a menu, including the outside option, for $x\in X_0$, formally defined in Appendix~\ref{app:reduction}. For revenue maximization, it is without loss to restrict attention to menus with $w(\mathbf0)=0$; for these menus,
\[
\Rev(\pi,t)=\int_{X_0}w(x)\dd\kappa_f(x).
\]
Appendix~\ref{app:revenue} establishes this normalization and revenue representation.

For $p\in\R$, define the nonbuyer and buyer regions on $X_0$ by
\begin{equation}
N_p:=\{x\in X_0:V_{\FI}(x)<p\},
\qquad
B_p:=\{x\in X_0:V_{\FI}(x)\geq p\}.
\label{eq:regions}
\end{equation}

Let
\begin{equation}
\begin{aligned}
Y
&:=
\left\{
y\in\R_+^{|\Omega|\times |A|}:
\sum_{a\in A}y_{\omega a}
=
\sum_{a\in A}y_{\omega' a}
\text{ for all }\omega,\omega'
\right\},\\
\lambda(y)
&:=
\sum_{a\in A}y_{\omega a},
\qquad y\in Y.
\end{aligned}
\label{eq:scaled-experiments}
\end{equation}
Intuitively, $Y$ consists of scaled action-recommendation experiments, where $\lambda(y)$ is the common scale across states.
For $\lambda(y)>0$, the normalized array $q(a\mid\omega):=y_{\omega a}/\lambda(y)$ is an experiment with signal set $A$, since its probabilities sum to one in each state. Appendix~\ref{app:reduction} shows that restricting attention to such experiments loses no revenue. The scale $\lambda(y)$ is used to define the function classes below; $y$ itself specifies signal probabilities when $\lambda(y)=1$.

We next decompose the full-information value $V_{\FI}(x)$ into two components associated with buyers and nonbuyers. Intuitively, for a buyer, the experiment's action recommendation creates a loss relative to full information, captured by $c_B$. For a nonbuyer, the remaining part $c_N$ captures the value generated by the experiment itself.
More specifically, given a scaled action recommendation $y$, when the experiment recommends action $a$, type $x$ chooses the action $a'$ that minimizes the loss associated with that recommendation. Formally, we define
\begin{align}
c_B(x,y)
:&=
\sum_{a\in A}\min_{a'\in A}
\sum_{\omega\in\Omega}y_{\omega a}x_{\omega a'},\\
c_N(x,y)
:&=\lambda(y)V_{\FI}(x)-c_B(x,y)\\
&=
\lambda(y)\min_{a'\in A}\sum_{\omega\in\Omega}x_{\omega a'}
-c_B(x,y).
\end{align}
For $\lambda(y)>0$ and the normalized experiment $q=y/\lambda(y)$, these definitions give
\[
\begin{aligned}
c_N(x,y)&=\lambda(y)V_q(x),\\
c_B(x,y)&=\lambda(y)\bigl[V_{\FI}(x)-V_q(x)\bigr].
\end{aligned}
\]
Thus, $c_N$ is the scaled value of information, and $c_B$ is the scaled decision loss remaining after information. If $\lambda(y)=0$, then $y=\mathbf0$ and both functions vanish. Both quantities are defined for every type; their subscripts indicate the regions in which they enter the characterization.
Both functions are nonnegative.
Indeed, $c_B(x,y)\geq0$, and, for every $a'\in A$,
\[
c_B(x,y)
\leq
\sum_{a\in A}\sum_{\omega\in\Omega}y_{\omega a}x_{\omega a'}
=
\lambda(y)\sum_{\omega\in\Omega}x_{\omega a'}.
\]
Minimizing the right-hand side over $a'$ gives $c_N(x,y)\geq0$.

To state the optimality conditions, we next introduce the class of $c$-concave functions, a generalization of concave functions that is defined relative to a given function $c$. This notion is commonly used in optimal transport and related optimization problems.
\begin{definition}[$c$-concave functions]
For a function $c:X_0\times Y\to\R$, a continuous function $\phi:X_0\to\R$ is called $c$-concave if there is a function $\psi:Y\to\R\cup\{-\infty\}$ such that
\[
\phi(x)=\inf_{y\in Y}\{c(x,y)-\psi(y)\}
\]
for every $x\in X_0$.
\end{definition}

For each $y$, $\psi(y)$ shifts $c(\cdot,y)$ by a constant, and $\phi$ takes the lower envelope of these shifted functions. Setting $\psi(y)=-\infty$ excludes $y$ from the envelope.

To relate this definition to menu choice, consider a menu of action-recommendation experiments $(q_j,t_j)$, including the no-information option at zero price. The identities above imply
\[
\begin{aligned}
-w(x)&=\inf_j\{-c_N(x,q_j)+t_j\},\\
V_{\FI}(x)-w(x)-p&=\inf_j\{c_B(x,q_j)+t_j-p\}.
\end{aligned}
\]
Thus, $-w$ is $(-c_N)$-concave, while $V_{\FI}-w-p$ is $c_B$-concave. These are the two types of functions used to compare an alternative menu with the posted-price benchmark.

We can now state the conditions under which posted pricing is revenue optimal. These conditions rule out profitable screening of both nonbuyers and buyers.
\begin{theorem}[Posted-pricing characterization]
\label{thm:characterization}
Posted pricing at price $p$ is revenue optimal if and only if
\begin{equation}
\int_{N_p}\phi(x)\dd\kappa_f(x)\geq0
\qquad
\text{for every $(-c_N)$-concave function $\phi:X_0\to\R$},
\label{eq:nonbuyer-condition}
\end{equation}
and
\begin{equation}
\int_{B_p}\phi(x)\dd\kappa_f(x)\geq0
\qquad
\text{for every $c_B$-concave function $\phi:X_0\to\R$}.
\label{eq:buyer-condition}
\end{equation}
\end{theorem}

The two conditions separate the two possible sources of profitable screening.
On $N_p$, $c_N$ records the value created by a scaled partial experiment, and $(-c_N)$-concave functions are the negatives of the upper envelopes generated by offering several such options.
Condition \eqref{eq:nonbuyer-condition} says that these options cannot profitably attract nonbuyers.
On $B_p$, $c_B$ records the decision loss left after an experiment, and $c_B$-concave functions are the corresponding lower envelopes.
Condition \eqref{eq:buyer-condition} says that varying information quality and payments cannot profitably screen the buyers who already purchase full information.

Theorem~\ref{thm:characterization} thus separates the verification of optimality into two conditions. Checking \eqref{eq:nonbuyer-condition} and \eqref{eq:buyer-condition} separately suffices to rule out every profitable deviation, including menus that simultaneously attract nonbuyers and screen existing buyers.

More explicitly, for $p>0$, the posted-price utility is $w_p(x)=\max\{V_{\FI}(x)-p,0\}$. For any normalized alternative mechanism using action recommendations, the revenue representation gives
\[
\begin{aligned}
\Rev(\pi,t)-\rho(p)
&=-\int_{N_p}(-w(x))\dd\kappa_f(x)\\
&\quad-\int_{B_p}\bigl[V_{\FI}(x)-w(x)-p\bigr]\dd\kappa_f(x).
\end{aligned}
\]
The menu identities above place the two integrands in the corresponding test classes. Each condition therefore makes its contribution to the revenue difference nonpositive. Optimality is relative to all mechanisms in \eqref{eq:seller-problem}, so any price satisfying the theorem must in particular belong to $\mathcal P^*$. Appendix~\ref{app:characterization-proof} proves the necessity of the two integral conditions by approximating the test functions with finite envelopes and constructing feasible small changes to the benchmark menu.

\subsection{Examples}

The next two examples illustrate how
Theorem~\ref{thm:characterization} can be used to establish
or rule out the optimality of posted pricing.

\begin{example}[Binary matching with independent uniform priors and stakes]
\label{ex:uniform-binary-matching}
Let
\[
\Omega=A=\{0,1\},
\qquad
\mu_\theta(1)=\mu,
\qquad
u_\theta(\omega,a)
=
u\,\mathbf 1\{a=\omega\},
\]
where $\theta=(\mu,u)$ and
\[
\mu\sim U[\underline\mu,\overline\mu],
\qquad
u\sim U[\underline u,\overline u],
\qquad
\mu\mathrel{\perp\!\!\!\perp}u,
\]
with
\[
0\leq\underline\mu<\overline\mu\leq1,
\qquad
0<\underline u<\overline u.
\]
The two potentially nonzero loss coordinates are
\[
x_{0,1}=(1-\mu)u,
\qquad
x_{1,0}=\mu u,
\]
and the value of full information is
\[
V_{\FI}(x)=u\min\{\mu,1-\mu\}.
\]
\end{example}

\begin{proposition}
\label{prop:uniform-binary-matching}
In Example~\ref{ex:uniform-binary-matching}, posted pricing
at every $p\in\mathcal P^*$ is revenue optimal among all
incentive-compatible and individually rational menus
of experiments.
\end{proposition}

Theorem~\ref{thm:characterization} requires inequalities
for entire classes of functions. The proof verifies
these inequalities simultaneously by using an order
that all functions in each class preserve.
On the buyer region, every $c_B$-concave function is
nondecreasing in each loss coordinate.
The proof pairs the positive and negative mass of
$\kappa_f$ so that the point carrying positive mass has
weakly larger loss coordinates.
This proves the buyer-side inequality for every
$c_B$-concave function at once.

On the nonbuyer region, the proof uses a different order.
It pairs the positive mass away from the origin with
part of the negative mass so that every experiment has
weakly greater value at the latter point.
Every $(-c_N)$-concave function weakly decreases along
these pairs.
After subtracting its value at the origin, such a function
is also nonpositive. Thus both the paired mass and the
remaining negative mass give nonnegative contributions
to the required integral.
The atom at the origin contributes zero.
The uniform distribution allows these comparisons to
be constructed explicitly.
Appendix~\ref{app:uniform-binary-matching} gives the full proof.

\begin{example}[Two independent binary prediction problems]
\label{ex:two-binary-problems}
Let
\[
\Omega=A=\{0,1\}^2,
\qquad
\omega=(\omega_1,\omega_2),
\]
and suppose that the two state components are independent fair coins:
\[
\omega_1,\omega_2
\overset{\mathrm{iid}}{\sim}
\operatorname{Bernoulli}\!\left(\frac12\right).
\]
Thus the common prior is $\mu(\omega)=1/4$ for every
$\omega\in\{0,1\}^2$.
The buyer's private type is
\[
\theta=(u_1,u_2),
\qquad
u_1,u_2\overset{\mathrm{iid}}{\sim}U[0,1],
\]
where $u_i$ is the importance of correctly predicting
$\omega_i$. The payoff is
\[
u_\theta(\omega,a)
=
u_1\mathbf 1\{a_1=\omega_1\}
+
u_2\mathbf 1\{a_2=\omega_2\}.
\]
For the induced loss vector $x(u_1,u_2)$, the value of full information is
\[
V_{\FI}\bigl(x(u_1,u_2)\bigr)=\frac{u_1+u_2}{2}.
\]
\end{example}

\begin{proposition}
\label{prop:two-binary-problems}
In Example~\ref{ex:two-binary-problems}, the unique
optimal full-information posted price is
\[
p^*=\frac1{\sqrt6},
\qquad
\rho(p^*)=\frac{\sqrt6}{9}.
\]
However, no full-information posted price is revenue
optimal among all incentive-compatible and individually
rational menus of experiments.
\end{proposition}

Appendix~\ref{app:two-binary-problems} proves
Proposition~\ref{prop:two-binary-problems} using
Theorem~\ref{thm:characterization}.
The function
\[
\Phi\bigl(x(u_1,u_2)\bigr)
:=
\frac12\min\left\{u_1,u_2,\frac13\right\}
\]
is $c_B$-concave and satisfies
\[
\int_{B_{p^*}}\Phi(x)\dd\kappa_f(x)
=
\frac{7-3\sqrt6}{54}
<0.
\]
Thus the buyer-side condition in
Theorem~\ref{thm:characterization} fails.

For completeness, consider the menu offering an experiment
that reveals only $\omega_1$ at price $1/3$, an experiment
that reveals only $\omega_2$ at price $1/3$, and full
information at price $5/12$.
The utilities from the outside option and these three
offers are, respectively,
\[
0,\qquad
\frac{u_1}{2}-\frac13,\qquad
\frac{u_2}{2}-\frac13,\qquad
\frac{u_1+u_2}{2}-\frac5{12}.
\]
Comparing these utilities shows that, except on
boundaries of probability zero, the experiment revealing
only $\omega_1$ is chosen when
\[
u_1\geq\frac23,
\qquad
u_2\leq\frac16,
\]
and the experiment revealing only $\omega_2$ is chosen when
\[
u_2\geq\frac23,
\qquad
u_1\leq\frac16.
\]
Each of these regions has area $1/18$.
Full information is chosen when
\[
u_1\geq\frac16,
\qquad
u_2\geq\frac16,
\qquad
u_1+u_2\geq\frac56.
\]
This region has area
\[
\left(\frac56\right)^2
-\frac12\left(\frac12\right)^2
=
\frac{41}{72}.
\]
Since $(u_1,u_2)$ is uniform on $[0,1]^2$, these areas
are the purchase probabilities.
The menu therefore earns
\[
\frac5{12}\cdot\frac{41}{72}
+
2\cdot\frac13\cdot\frac1{18}
=
\frac{79}{288}
>
\frac{\sqrt6}{9}.
\]

\section{A stochastic sufficient condition}\label{sec:sufficient-condition}

We now give a sufficient condition stated directly in terms of the type distribution. Unlike Theorem~\ref{thm:characterization}, it does not require the additional regularity assumptions imposed in Section~\ref{sec:characterization}.

\begin{theorem}[Normalized-loss condition]
\label{prop:stochastic-condition}
Suppose that the regular conditional distribution of the normalized loss
$x/V_{\FI}(x)$ given a positive value $V_{\FI}(x)=\hat v$ admits a version
under which, for every bounded Borel measurable coordinatewise
nondecreasing function $\phi:\R_+^{|\Omega|\times |A|}\to\R$,
\begin{equation}
\hat v\longmapsto
\E_{x\sim F}\!\left[
\phi\!\left(\frac{x}{\hat v}\right)
\,\middle|\,
V_{\FI}(x)=\hat v
\right]
\quad\text{is nonincreasing}
\label{eq:conditional-fosd}
\end{equation}
on $\operatorname{supp}(V_{\FI}(x))\cap(0,\infty)$.
Then posted pricing at every $p\in\mathcal P^*$ is revenue optimal.
\end{theorem}

Equivalently, the conditional distribution of the normalized loss $x/V_{\FI}(x)$ admits a version that is nonincreasing in the positive value of $V_{\FI}(x)$ in the multivariate first-order stochastic order. The same version is used for all test functions in \eqref{eq:conditional-fosd}.

To understand the condition, write $z:=x/\hat v$ for the normalized loss.
Normalization separates the buyer's overall willingness to pay for full
information, $\hat v$, from the pattern of losses, $z$, which determines the
relative value of partial information. For any experiment $\pi$,
\[
\frac{V_\pi(x)}{\hat v}
=1-\sum_{s\in\mathcal S}\min_{a\in A}
\sum_{\omega\in\Omega}\pi(s\mid\omega)z_{\omega a}.
\]
The sum is the residual decision loss as a fraction of the value of full
information. It is nondecreasing in every coordinate of $z$. Thus, smaller
normalized losses mean that a given experiment captures a larger fraction
of the value of full information. Under \eqref{eq:conditional-fosd}, this
fraction is stochastically nondecreasing in $\hat v$ for every experiment.

This restriction limits the seller's ability to screen buyers by offering
different qualities of information. A cheap partial-information product
intended to attract buyers with a low $\hat v$ can also provide buyers with a high
$\hat v$ with an attractive substitute for full information. To keep these
buyers purchasing full information, the seller must leave them enough
utility to deter switching to the cheaper product. Hence, revenue from
expanding sales to low-value buyers comes at the cost of the payments that
can be extracted from high-value buyers. Theorem~\ref{prop:stochastic-condition}
states that, under the normalized-loss condition, this trade-off cannot
raise revenue above the best full-information posted price.

The intuition is that a cheaper, less informative experiment can attract low-value types without drawing away high-value types only if the latter are willing to pay enough to avoid the loss of information. Under \eqref{eq:conditional-fosd}, one can couple types across full-information values so that, along each resulting path, a fixed partial experiment leaves a weakly smaller fraction of the full-information value unrealized at higher values. Thus a cheap option that is attractive to a low-value type can also be attractive to a high-value type. To keep the latter buying full information, the seller must leave her enough utility to prefer it to the cheaper option. The proof in Appendix~\ref{app:stochastic-proof} formalizes this trade-off and bounds revenue on each path by that from a best full-information posted price.

In the binary matching model with a fixed prior, an increasing generalized failure rate of the stake distribution implies the stochastic-order condition.
\begin{example}[Binary matching with a fixed prior and IGFR stakes]
\label{ex:igfr-binary-matching}
Let
\[
\Omega=A=\{0,1\},
\qquad
\mu_\theta(0)=\mu_\theta(1)=\frac12,
\]
and let the buyer's type be $\theta=(u_0,u_1)$, where
\[
u_0,u_1\overset{\mathrm{iid}}{\sim}G,
\qquad
u_\theta(\omega,a)=u_\omega\mathbf 1\{a=\omega\}.
\]
Assume that $G$ is absolutely continuous, with support
$[\underline u,\overline u]$, where $0\leq\underline u<\overline u<\infty$.
Assume that its density $g$ is continuous and strictly positive on
$(\underline u,\overline u)$ and that
\begin{equation}
\operatorname{GFR}_G(u)
:=
\frac{u g(u)}{1-G(u)}
\quad\text{is nondecreasing on }(\underline u,\overline u).
\label{eq:igfr}
\end{equation}
The IGFR condition in \eqref{eq:igfr} holds for familiar stake
distributions, including the uniform distribution on $[0,B]$ for any
$B>0$ and the beta distribution on $[0,1]$ for any positive shape
parameters \citep{lariviere2006igfr}.
\end{example}

\begin{proposition}
\label{prop:igfr-binary-matching}
In Example~\ref{ex:igfr-binary-matching}, posted pricing at every
$p\in\mathcal P^*$ is revenue optimal among all incentive-compatible and
individually rational menus of experiments.
\end{proposition}

Appendix~\ref{app:igfr-binary-matching} verifies condition~\eqref{eq:conditional-fosd} and applies Theorem~\ref{prop:stochastic-condition}.

\section{Conclusion}\label{sec:conclusion}
This paper identifies when a monopolistic seller can maximize revenue by selling full information at a single posted price to a buyer with privately known beliefs and payoffs. Under regularity assumptions, we derive two families of integral inequalities for verifying optimality. The first condition rules out revenue gains from attracting nonbuyers with cheaper partial information. The second rules out revenue gains from screening existing buyers by varying information quality and prices. These conditions are jointly necessary and sufficient, allowing optimality to be established without solving for an optimal menu.

We also give a distributional sufficient condition that does not require the additional regularity assumptions used in the characterization. If the conditional distribution of losses normalized by the value of full information is nonincreasing in that positive value in the multivariate first-order stochastic order, then an optimal full-information posted price is optimal among all feasible menus. Under this condition, partial information tends to be relatively more valuable to buyers who value full information more, limiting the seller's ability to use cheaper information products to screen buyers profitably.

\newpage

\appendix

\setcounter{lemma}{0}
\renewcommand{\thelemma}{A\arabic{lemma}}

\section{Reduction to loss types and action recommendations}
\label{app:reduction}

Let
\[
\mathcal E_A
:=
\left\{
q\in[0,1]^{|\Omega|\times |A|}:
\sum_{a\in A}q(a\mid\omega)=1
\text{ for every }\omega
\right\}
\]
be the compact set of action-recommendation experiments.
We identify $q\in\mathcal E_A$ with the element of $Y$ given by $y_{\omega a}=q(a\mid\omega)$. Under this identification, we have $\mathcal E_A\subseteq Y$, and $\lambda(q)=1$ for every $q\in\mathcal E_A$.

\begin{lemma}[Mechanism reduction]
\label{lem:mechanism-reduction}
Starting from direct mechanisms indexed by the primitive type $\theta$, it is without loss for revenue maximization to use mechanisms indexed by $x$ whose assigned experiments belong to $\mathcal E_A$.
\end{lemma}

\begin{proof}
Begin with a direct mechanism indexed by $\theta$.
For each report $\hat\theta$, write $\pi_{\hat\theta}:=\pi(\hat\theta)$.
For each signal $s$ of this experiment, choose
\[
a_{\hat\theta}(s)
\in
\operatorname*{arg\,min}_{a\in A}
\sum_{\omega\in\Omega}
\pi_{\hat\theta}(s\mid\omega)x_{\hat\theta,\omega a}.
\]
Merge all signals that induce the same chosen action, defining
\[
\widehat\pi_{\hat\theta}(a\mid\omega)
:=
\sum_{s:a_{\hat\theta}(s)=a}
\pi_{\hat\theta}(s\mid\omega).
\]
Replacing $\pi_{\hat\theta}$ with $\widehat\pi_{\hat\theta}$ leaves the assigned value unchanged for type $\hat\theta$: within each merged cell, the common action $a_{\hat\theta}(s)$ attains the sum of the original minima.
For every other type, $\widehat\pi_{\hat\theta}$ is a garbling of $\pi_{\hat\theta}$ and therefore weakly reduces the value of deviating to report $\hat\theta$.
Thus, truthful utilities are unchanged, while utilities from deviations weakly decrease. Hence incentive compatibility, individual rationality, and revenue are preserved.

It remains to collapse primitive types that induce the same $x$.
Recall that $\overline v=\max_{x\in X}V_{\FI}(x)$.
Individual rationality gives $t(\theta)\leq\overline v$.
Fixing one report $\theta_0$, its incentive constraint gives the common lower bound
\[
t(\theta)
\geq
t(\theta_0)
+V_{\pi(\theta)}(x_{\theta_0})
-V_{\pi(\theta_0)}(x_{\theta_0})
\geq t(\theta_0)-\overline v.
\]
After adjoining the outside option, the closure of the mechanism's contract range is therefore compact in $\mathcal E_A\times\R$.

If two primitive types $\theta$ and $\theta'$ induce the same $x$, i.e.,
$x_\theta=x_{\theta'}=x$, they have the same value for every contract.
Their two incentive constraints imply $V_{\pi(\theta)}(x)-t(\theta)
\geq
V_{\pi(\theta')}(x)-t(\theta')$ and $V_{\pi(\theta')}(x)-t(\theta')
\geq
V_{\pi(\theta)}(x)-t(\theta).$
Hence, their assigned contracts give the same utility:
\[
V_{\pi(\theta)}(x)-t(\theta)
=
V_{\pi(\theta')}(x)-t(\theta').
\]

For each $x$, consider the contracts in the closure of the contract range
that maximize $V_\pi(x)-t$, and select one with the highest payment.
By incentive compatibility, the contracts assigned to primitive types that
induce $x$ are utility-maximizing over the contract range. Since
$V_\pi(x)-t$ is continuous in $(\pi,t)$, the supremum over the contract range
equals the maximum over its closure. Hence, the selected contract gives the
same utility as their assigned contracts and has weakly higher payment.
Replacing all such assigned contracts with the selected contract therefore
preserves incentive compatibility and individual rationality and weakly raises revenue.
By the measurable maximum theorem, we can choose such a utility-maximizing contract with the highest payment measurably in $x$.
The resulting mechanism depends only on $x$ and weakly raises revenue.

Conversely, any $x$-indexed mechanism can be implemented in the primitive model by assigning type $\theta$ the contract prescribed for $x_\theta$.
\end{proof}

For later use, extend the truthful indirect utility of an $x$-indexed mechanism from $X$ to $X_0$ by
\begin{equation}
w(x)
:=
\max\left\{
0,\sup_{r\in X}
\bigl[V_{\pi(r)}(x)-t(r)\bigr]
\right\}.
\label{eq:indirect-utility}
\end{equation}
For $x\in X$, incentive compatibility and individual rationality imply $w(x)=V_{\pi(x)}(x)-t(x)$.
The functions $V_q$, $q\in\mathcal E_A$, have a common Lipschitz constant on $X_0$, so $w$ is Lipschitz as well.

\section{Transformed revenue and the price threshold}
\label{app:revenue}
We first record the revenue calculation used in the characterization. Fix an incentive-compatible and individually rational mechanism $(\pi,t)$. Recall that
\[
w(x)
=
\max\left\{
0,\sup_{r\in X}
\bigl[V_{\pi(r)}(x)-t(r)\bigr]
\right\}.
\]
By incentive compatibility and individual rationality, we have
\begin{align*}
    w(x)=V_{\pi(x)}(x)-t(x).
\end{align*}
Fix a differentiability point $x$ in the interior of $X$ relative to $\mathcal L$. For sufficiently small $h$ of either sign, type $(1+h)x$ belongs to $X$ and can select the contract assigned to $x$. By positive homogeneity,
\[
w((1+h)x)\geq V_{\pi(x)}((1+h)x)-t(x)
=w(x)+hV_{\pi(x)}(x).
\]
Taking directional derivatives for both signs of $h$ gives $x\cdot\nabla_{\mathcal L}w(x)=V_{\pi(x)}(x)$. Since $w$ is Lipschitz, we obtain almost everywhere on $X$
\begin{equation}
t(x)=x\cdot\nabla_{\mathcal L}w(x)-w(x).
\label{eq:payment-envelope}
\end{equation}

Applying the divergence theorem to $x f(x)w(x)$ on $X\subseteq\mathcal L$, we obtain
\[
\int_X \nabla_{\mathcal L}\cdot\bigl(xf(x)w(x)\bigr)\,dx
=
\int_{\partial X}f(x)w(x)x\cdot n_X(x)\,\dd\sigma_X(x).
\]

Since \(\nabla_{\mathcal L}\cdot x=d\), we have
\[
\nabla_{\mathcal L}\cdot\bigl(xf(x)w(x)\bigr)
=
df(x)w(x)
+w(x)x\cdot\nabla_{\mathcal L}f(x)
+f(x)x\cdot\nabla_{\mathcal L}w(x).
\]
Therefore,
\[
\begin{aligned}
\int_X f(x)x\cdot\nabla_{\mathcal L}w(x)\,\dd x
&=
\int_{\partial X}f(x)w(x)x\cdot n_X(x)\,\dd\sigma_X(x)\\
&\quad
-\int_X w(x)
\left[
x\cdot\nabla_{\mathcal L}f(x)+df(x)
\right]\,\dd x.
\end{aligned}
\]
Using $t(x)=x\cdot\nabla_{\mathcal L}w(x)-w(x),$
the revenue can be written as
\[
\begin{aligned}
\Rev(\pi,t)
&=\int_X t(x)f(x)\,\dd x\\
&=\int_X f(x)x\cdot\nabla_{\mathcal L}w(x)\,\dd x
-\int_X w(x)f(x)\,\dd x.
\end{aligned}
\]

Substituting the previous expression yields
\[
\begin{aligned}
\Rev(\pi,t)
&=
\int_{\partial X}f(x)w(x)x\cdot n_X(x)\,\dd\sigma_X(x)\\
&\quad
-\int_X w(x)
\left[
x\cdot\nabla_{\mathcal L}f(x)+(d+1)f(x)
\right]\,\dd x.
\end{aligned}
\]
By the definition of \(\kappa_f\), with \(\phi=w\),
\[
\begin{aligned}
\int_{X_0}w(x)\,d\kappa_f(x)
&=
w(\mathbf 0)
+\int_{\partial X}f(x)w(x)x\cdot n_X(x)\,\dd\sigma_X(x)\\
&\quad
-\int_X w(x)
\left[
x\cdot\nabla_{\mathcal L}f(x)+(d+1)f(x)
\right]\,\dd x.
\end{aligned}
\]
Hence,
\[
\Rev(\pi,t)
=
\int_{X_0}w(x)\,\dd\kappa_f(x)-w(\mathbf0).
\]

This is the information-design analogue of the calculation in \citet{daskalakis2017strong}.

The term $w(\mathbf0)$ can be removed by normalization.
Since every experiment has nonnegative value, \eqref{eq:indirect-utility} implies $w(x)\geq w(\mathbf0)$ for every $x\in X$.
If $w(\mathbf0)>0$, raise every mechanism payment by $w(\mathbf0)$.
The ranking of contracts is unchanged, every type's utility falls by $w(\mathbf0)$ but remains nonnegative, and revenue rises by that amount.
Thus it suffices to consider normalized mechanisms for which
\begin{equation}
w(\mathbf0)=0,
\qquad
\Rev(\pi,t)=\int_{X_0}w(x)\dd\kappa_f(x).
\label{eq:normalized-revenue}
\end{equation}
Equivalently, all payments in the induced contract range are nonnegative.

Taking $\phi\equiv1$ in \eqref{eq:transformed-measure} and applying the divergence theorem to $xf(x)$ also gives
\begin{equation}
\kappa_f(X_0)=0.
\label{eq:zero-total-mass}
\end{equation}

\begin{lemma}[Interior optimal prices]
\label{lem:interior-price}
Every $p\in\mathcal P^*$ satisfies
\[
\underline v<p<\overline v.
\]
In particular, $p>0$.
\end{lemma}

\begin{proof}
For $\widetilde p<\underline v$, every type buys and $\rho(\widetilde p)=\widetilde p$, whereas $\rho(\underline v)=\underline v$.
Thus an optimal price cannot lie below $\underline v$, and assumption \eqref{eq:lower-endpoint} rules out equality.
Since $V_{\FI}\geq0$, we have $\underline v\geq0$. Moreover,
$\underline v\notin\mathcal P^*$ implies
\[
\max_q\rho(q)>\rho(\underline v)=\underline v\geq0,
\]
Absolute continuity of the distribution of $v$ gives $\Pp[v=\overline v]=0$.
Thus $\rho(\overline v)=0$. Since prices above $\overline v$ also earn zero, we have  $p<\overline v$.
\end{proof}

For use only in this appendix, define the strict-buyer and threshold sets
\begin{equation}
B_p^\circ:=\{x\in X_0:V_{\FI}(x)>p\},
\qquad
T_p:=\{x\in X_0:V_{\FI}(x)=p\}.
\label{eq:threshold-set}
\end{equation}

\begin{lemma}[No transformed mass at the threshold]
\label{lem:threshold-mass}
For every $p\in\mathcal P^*$,
\[
|\kappa_f|(T_p)=0.
\]
\end{lemma}

\begin{proof}
Fix $p\in\mathcal P^*$. By Lemma~\ref{lem:interior-price}, $p>0$.
The utility under posted pricing at a positive price $\widetilde p$ is
$(V_{\FI}(x)-\widetilde p)_+$, so \eqref{eq:normalized-revenue} gives
\[
\rho(\widetilde p)
=
\int_{X_0}(V_{\FI}(x)-\widetilde p)_+\dd\kappa_f(x).
\]
For $0<|h|<p$, define
\[
D_h(x)
:=
\frac{(V_{\FI}(x)-p-h)_+-(V_{\FI}(x)-p)_+}{h}.
\]
Then
\[
\frac{\rho(p+h)-\rho(p)}{h}
=
\int_{X_0}D_h(x)\dd\kappa_f(x).
\]
The positive-part function is $1$-Lipschitz, so $|D_h(x)|\leq1$.
Moreover, pointwise on $X_0$,
\[
\lim_{h\downarrow0}D_h(x)=-\mathbf1\{V_{\FI}(x)>p\},
\qquad
\lim_{h\uparrow0}D_h(x)=-\mathbf1\{V_{\FI}(x)\geq p\}.
\]
Dominated convergence with respect to $|\kappa_f|$ therefore yields
\begin{equation}
\rho'_+(p):=\lim_{h\downarrow 0}\frac{\rho(p+h)-\rho(p)}{h}=-\kappa_f(B_p^\circ),\,
\rho'_-(p)=\lim_{h\uparrow 0}\frac{\rho(p+h)-\rho(p)}{h}=-\kappa_f(B_p^\circ\cup T_p).
\label{eq:posted-derivatives}
\end{equation}
The assumed continuous density of $v$ makes $\rho$ differentiable at the interior price $p$, so \eqref{eq:posted-derivatives} implies $\kappa_f(T_p)=0$.

Let $L_a(x):=\sum_{\omega\in\Omega}x_{\omega a}$.
Since $V_{\FI}=\min_{a\in A}L_a$,
\[
T_p\subseteq\bigcup_{a\in A}\{x\mid L_a(x)=p\}.
\]
For each $a\in A$, the restriction of $L_a$ to $\mathcal L$ is linear.
If $\nabla_{\mathcal L}L_a=0$, its level set at $p>0$ is empty; otherwise, that level set is an affine hyperplane in $\mathcal L$.
Thus $T_p$ has $d$-dimensional Lebesgue measure zero.
Moreover, $\mathbf0\notin T_p$ by Lemma~\ref{lem:interior-price}.
Only the boundary term in \eqref{eq:transformed-measure} can therefore charge $T_p$.

It remains to pass from zero signed mass to zero total variation.
By Lemma~\ref{lem:interior-price}, there is $\tilde{x}\in X$ with $V_{\FI}(\tilde{x})>p$, and hence $L_a(\tilde{x})>p$ for every $a$.
Since $X$ is convex, if $\{x\mid L_a(x)=p\}\cap \operatorname{int}_{\mathcal L}(X)\neq\emptyset$,
$\{x\mid L_a(x)=p\}\cap\partial X$ has zero $\sigma_X$-measure.
Hence, up to a $\sigma_X$-null set,
$\partial X\cap\{x\mid L_a(x)=p\}$ is contained in a supporting face of $X$.
In the supporting-hyperplane case, since $L_a(\tilde{x})>p$, we have $X\subseteq \{x\mid L_a(x)\geq p\}$. The outward normal on this face is therefore $-\nabla_{\mathcal L}L_a/\|\nabla_{\mathcal L}L_a\|$, and
\[
x\cdot n_X(x)
=-
\frac{p}{\|\nabla_{\mathcal L}L_a\|}<0.
\]
Because $A$ is finite, the restriction of the boundary term, and hence of $\kappa_f$, to $T_p$ is a nonpositive measure.
Its total mass is zero, so it is the zero measure.
\end{proof}

\section{Proof of the characterization}
\label{app:characterization-proof}

We use the following elementary compactness fact.

\begin{lemma}[Finite envelope approximation]
\label{lem:envelope-approximation}
Let $c$ be either $-c_N$ or $c_B$, and let $\phi$ be a $c$-concave function on $X_0$.
For every $\varepsilon>0$, there are $y_1,\ldots,y_m\in Y$ and $\psi_1,\ldots,\psi_m\in\R$ such that
\[
\phi(x)
\leq
\min_{1\leq k\leq m}
\{c(x,y_k)-\psi_k\}
\leq \phi(x)+\varepsilon
\qquad\text{for every }x\in X_0.
\]

Moreover, if $c=-c_N$ and $\bar\phi:=\phi-\phi(\mathbf0)$, then the finite minimum approximating $\bar\phi$ may be chosen with $\psi_k\leq0$ and with the zero function as one of its pieces.
\end{lemma}

\begin{proof}
Because $\phi$ is $c$-concave, there is a function $\psi:Y\to\R\cup\{-\infty\}$ such that
\[
\phi(x)=\inf_{y\in Y}\{c(x,y)-\psi(y)\}.
\]
Fix $\varepsilon>0$.
For each $x\in X_0$, choose $y_x\in Y$ such that
\[
c(x,y_x)-\psi(y_x)<\phi(x)+\varepsilon.
\]
Since both $\phi$ and $c(\cdot,y_x)$ are continuous, there is a relatively open neighborhood $U(x)$ of $x$ on which
\[
c(z,y_x)-\psi(y_x)<\phi(z)+\varepsilon
\]
holds for all $z\in U(x)$.

The sets $U(x)$ form an open cover of $X_0$. Since $X_0$ is compact, there exists a finite subcover $U(x_1),\dots,U(x_K)$. Set $y_k=y_{x_k}$ for each $k$.

Let $\phi_K(x)=\min_{k=1,\cdots,K} \{c(x,y_k)-\psi(y_k)\}.$ By construction, we have $\phi(x)\leq \phi_K(x)$.
For any $x\in X_0$, there exists $x_k$ such that $x\in U(x_k)$. Then, we have
\[
c(x,y_k)-\psi(y_k)<\phi(x)+\varepsilon.
\]
Hence, we have
\[
\phi_K(x)<\phi(x)+\varepsilon.
\]

For the final assertion, suppose that $c=-c_N$ and set $\bar\psi(y):=\psi(y)+\phi(\mathbf0)$.
Then
\[
\bar\phi(x)=\inf_{y\in Y}\{-c_N(x,y)-\bar\psi(y)\},
\qquad
0=\bar\phi(\mathbf0)=\inf_{y\in Y}\{-\bar\psi(y)\}.
\]
Hence $\sup_{y\in Y}\bar\psi(y)=0$, so every  $\bar\psi(y)$ is nonpositive.

Since $c_N\geq0$, it also follows that $\bar\phi\leq0$.
Thus the finite minimum may be formed with nonpositive constants, and adjoining the piece $-c_N(\cdot,\mathbf0)-0=0$ preserves both approximation inequalities.
\end{proof}

\begin{proof}[Proof of Theorem~\ref{thm:characterization}]
For every $q\in\mathcal E_A$, the definitions give
\begin{equation}
c_N(x,q)=V_q(x),
\qquad
c_B(x,q)=V_{\FI}(x)-V_q(x).
\label{eq:cost-value-identities}
\end{equation}

By Lemma~\ref{lem:mechanism-reduction} and \eqref{eq:normalized-revenue}, consider an arbitrary normalized mechanism using action recommendations.
Add an outside-option index $\dagger\notin X$ and extend the menu by taking $\pi(\dagger)$ to be any constant-recommendation experiment in $\mathcal E_A$ and setting $t(\dagger)=0$.
Define
\[
\psi_w(y)
:=
\sup\{-t(r):r\in X\cup\{\dagger\},\ \pi(r)=y\},
\qquad
\sup\varnothing:=-\infty.
\]
Normalized payments are nonnegative, so $\psi_w:Y\to\R\cup\{-\infty\}$.
Grouping identical experiments in \eqref{eq:indirect-utility} and using \eqref{eq:cost-value-identities} gives
\[
-w(x)
=
\inf_{y\in Y}\{-c_N(x,y)-\psi_w(y)\}
=
\inf_{y\in Y}\{(-c_N(x,y))-\psi_w(y)\},
\]
so $-w$ is $(-c_N)$-concave.
With the convention $p+(-\infty)=-\infty$, the same identities give
\[
V_{\FI}(x)-w(x)-p
=
\inf_{y\in Y}\{c_B(x,y)-[p+\psi_w(y)]\},
\]
so this function is $c_B$-concave.
These conclusions hold for every normalized mechanism.

We first show that conditions \eqref{eq:nonbuyer-condition}--\eqref{eq:buyer-condition} force $p>0$.
Choose $\widehat p\in\mathcal P^*$ and let $\widehat w=(V_{\FI}-\widehat p)_+$.
By Lemma~\ref{lem:interior-price}, $\widehat p>0$, so $\widehat w$ is the indirect utility of a normalized posted-price mechanism.
Hence $V_{\FI}-\widehat w-p$ is $c_B$-concave.
If $p\leq0$, then $B_p=X_0$, and \eqref{eq:buyer-condition}, \eqref{eq:normalized-revenue}, and \eqref{eq:zero-total-mass} give
\[
0
\leq
\int_{X_0}(V_{\FI}-\widehat w-p)\dd\kappa_f
=
-\rho(\widehat p)
<0,
\]
where we used that the zero-price full-information mechanism is normalized and has revenue zero, so $\int_{X_0}V_{\FI}\dd\kappa_f=0$.
This contradiction shows that $p>0$.

Therefore $w_p:=(V_{\FI}-p)_+$ is the indirect utility of a normalized posted-price mechanism, and \eqref{eq:normalized-revenue} gives $\rho(p)=\int_{X_0}w_p\dd\kappa_f$.
Since
\[
w-w_p
=
\begin{cases}
-(-w),&x\in N_p,\\
-(V_{\FI}-w-p),&x\in B_p,
\end{cases}
\]
conditions \eqref{eq:nonbuyer-condition}--\eqref{eq:buyer-condition} imply
\[
\Rev(\pi,t)-\rho(p)
=
-\int_{N_p}(-w)\dd\kappa_f
-\int_{B_p}(V_{\FI}-w-p)\dd\kappa_f
\leq0.
\]
This proves sufficiency.

For necessity, suppose that posted pricing at price $p$ is revenue optimal.
Since every posted-price mechanism is feasible, $\rho(p)\geq\rho(\widetilde p)$ for every $\widetilde p\in\R$.
Hence $p\in\mathcal P^*$, so Lemma~\ref{lem:interior-price} gives $p>0$ and Lemma~\ref{lem:threshold-mass} applies.

First take a $c_B$-concave function $\phi$.
Applying Lemma~\ref{lem:envelope-approximation} with approximation error $1/m$ gives finite envelopes
\[
\phi_m(x)
=
\min_{1\leq k\leq K_m}
\{c_B(x,y_{mk})-\psi^B_{mk}\}
\]
where $K_m<\infty$ and $\phi_m\to\phi$ uniformly.
Fix $m$ and choose $\tau>0$ so small that $\tau\lambda(y_{mk})\leq1$ and $p-\tau\psi^B_{mk}\geq0$ for every $k$.
If $y_{mk}\neq\mathbf0$, use $y_{mk}/\lambda(y_{mk})$ with probability $\tau\lambda(y_{mk})$ and full information otherwise, making this randomization independent of the state and revealing the realized branch; if $y_{mk}=\mathbf0$, use full information.
The resulting residual decision loss is $\tau c_B(\cdot,y_{mk})$.
Price this experiment at $p-\tau\psi^B_{mk}$.
Together with the outside option, these contracts induce the indirect utility
\[
\bigl[V_{\FI}(x)-p-\tau\phi_m(x)\bigr]_+.
\]
Let $\Rev_\tau$ denote the revenue of the resulting mechanism.
Revenue optimality gives $\Rev_\tau\leq\rho(p)$.
Together with \eqref{eq:normalized-revenue}, Lemma~\ref{lem:threshold-mass}, and dominated convergence with respect to $|\kappa_f|$, this gives
\[
0
\geq
\lim_{\tau\downarrow0}
\frac{\Rev_\tau-\rho(p)}{\tau}
=
-\int_{B_p}\phi_m(x)\dd\kappa_f(x).
\]
Letting $m\to\infty$ proves \eqref{eq:buyer-condition}.
Since $c_B(x,\mathbf0)=0$, every constant function is $c_B$-concave (set $\psi(\mathbf0)$ equal to minus the constant and $\psi(y)=-\infty$ otherwise).
Applying \eqref{eq:buyer-condition} to $1$ and $-1$ therefore yields
\begin{equation}
\kappa_f(B_p)=0.
\label{eq:buyer-zero-mass}
\end{equation}

Now let $\phi$ be $(-c_N)$-concave, and put $\bar\phi=\phi-\phi(\mathbf0)$.
Lemma~\ref{lem:envelope-approximation} gives nonpositive finite envelopes
\[
\bar\phi_m(x)
=
\min\left\{
0,
\min_{1\leq k\leq K_m}
\{-c_N(x,y_{mk})-\psi^N_{mk}\}
\right\},
\qquad
\psi^N_{mk}\leq0\quad(k=1,\ldots,K_m),
\]
converging uniformly to $\bar\phi$.
Fix $m$.
For sufficiently small $\tau>0$, if $y_{mk}\neq\mathbf0$, use $y_{mk}/\lambda(y_{mk})$ with probability $\tau\lambda(y_{mk})$ and no information otherwise, making this randomization independent of the state and revealing the realized branch; if $y_{mk}=\mathbf0$, use no information.
The resulting experiment has value $\tau c_N(\cdot,y_{mk})$.
Offer it at price $-\tau\psi^N_{mk}\geq0$, and also offer full information at price $p$.
The induced utility is
\[
\max\{w_p,-\tau\bar\phi_m\}.
\]
Optimality, \eqref{eq:normalized-revenue}, Lemma~\ref{lem:threshold-mass}, and dominated convergence imply
\[
\int_{N_p}\bar\phi_m(x)\dd\kappa_f(x)\geq0.
\]
Letting $m\to\infty$ gives the inequality for $\bar\phi$.
Equations \eqref{eq:zero-total-mass} and \eqref{eq:buyer-zero-mass} imply $\kappa_f(N_p)=0$, so adding back the constant $\phi(\mathbf0)$ does not change the integral.
This proves \eqref{eq:nonbuyer-condition} and completes the proof.
\end{proof}

\section{Proof of Proposition~\ref{prop:uniform-binary-matching}}
\label{app:uniform-binary-matching}

We first record three elementary facts used for the positive example.

\begin{lemma}[Experiment-value order on a binary-matching branch]
\label{lem:binary-branch-order}
Let $\Omega=A=\{0,1\}$.
Define
\[
x^L,x^R:
[0,1/2]\times(0,\infty)
\longrightarrow \mathbb R_+^{|\Omega|\times|A|}
\]
by
\[
x^L(\eta,\sigma)
:=
\begin{pmatrix}
0 & \sigma(1-\eta)\\
\sigma\eta & 0
\end{pmatrix},
\qquad
x^R(\eta,\sigma)
:=
\begin{pmatrix}
0 & \sigma\eta\\
\sigma(1-\eta) & 0
\end{pmatrix},
\]
where rows index states and columns index actions, both in the
order $0,1$.
For any $(\eta,\sigma),(\eta',\sigma')
\in(0,1/2]\times(0,\infty)$ satisfying
\[
\eta'\geq\eta,
\qquad
\sigma'\eta'\geq\sigma\eta,
\]
we have, for each $j\in\{L,R\}$,
\[
c_N\bigl(x^j(\eta',\sigma'),y\bigr)
\geq
c_N\bigl(x^j(\eta,\sigma),y\bigr)
\qquad
\text{for every }y\in Y.
\]
\end{lemma}

\begin{proof}
For $y=\mathbf0$, both sides are zero. For $y\neq\mathbf0$, put
$\lambda=\lambda(y)>0$ and define the experiment
$\pi(a\mid\omega):=y_{\omega a}/\lambda$ for each $a,\omega\in \{0,1\}$.
Then $c_N(x,y)=\lambda V_\pi(x)$.
First, consider $x^L$, and define
\[
\gamma_0:=\pi(0\mid0),
\qquad
\gamma_1:=\pi(1\mid1).
\]
For $x=x^L(\eta,\sigma)$, put
\[
v:=x_{1,0}=\sigma\eta,
\qquad
r:=\frac{x_{0,1}}{x_{1,0}}
=\frac{1-\eta}{\eta}\geq1.
\]
Thus
\[
x=
\begin{pmatrix}
0 & vr\\
v & 0
\end{pmatrix},
\qquad
V_{\FI}(x)=\min\{v,vr\}=v.
\]
By the definition of $V_\pi$, we have
\begin{align*}
V_\pi(x)
&=V_{\FI}(x)
-\sum_{s\in\{0,1\}}\min_{a\in\{0,1\}}
\sum_{\omega\in\{0,1\}}\pi(s\mid\omega)x_{\omega a}\\
&=v
-\min\{(1-\gamma_1)v,\gamma_0vr\}
-\min\{\gamma_1v,(1-\gamma_0)vr\}\\
&=vH_\pi(r),
\end{align*}
where
\[
H_\pi(r)
:=
1-\min\{1-\gamma_1,\gamma_0r\}
-\min\{\gamma_1,(1-\gamma_0)r\}.
\]
Each minimum in $H_\pi$ is nondecreasing in $r$, so $H_\pi$ is
nonincreasing.  Moreover, the two minima are bounded above by
$1-\gamma_1$ and $\gamma_1$, respectively; their sum is at most one,
so $H_\pi\geq0$.  Thus increasing $v$ and decreasing $r$ both weakly
increase $vH_\pi(r)$.  The assumptions imply
$v'=\sigma'\eta'\geq v$ and
$(1-\eta')/\eta'\leq(1-\eta)/\eta$, so
\[
V_\pi\bigl(x^L(\eta',\sigma')\bigr)
=
v'H_\pi\!\left(\frac{1-\eta'}{\eta'}\right)
\geq
vH_\pi\!\left(\frac{1-\eta}{\eta}\right)
=
V_\pi\bigl(x^L(\eta,\sigma)\bigr).
\]
Since $c_N(x,y)=\lambda V_\pi(x)$ and $\lambda>0$, we have the desired inequality for $x^L$.
For $x^R$, define
\[
\widetilde\pi(a\mid\omega)
:=\pi(1-a\mid1-\omega).
\]
Interchanging the state and action labels in the definition of
experiment value gives
\[
V_\pi\bigl(x^R(\eta,\sigma)\bigr)
=
V_{\widetilde\pi}\bigl(x^L(\eta,\sigma)\bigr).
\]
Applying the previous inequality to $\widetilde\pi$ yields
\[
V_\pi\bigl(x^R(\eta',\sigma')\bigr)
\geq
V_\pi\bigl(x^R(\eta,\sigma)\bigr).
\]
Multiplying by $\lambda$ proves the desired inequality for $x^R$ as well.
\end{proof}

\begin{lemma}[One-dimensional monotone matching with slack]
\label{lem:monotone-matching-slack}
Let $p>0$, and let $\alpha$ and $\beta$ be finite nonnegative
Borel measures on $[0,p)$ such that
\[
\beta([z,p))\geq\alpha([z,p))
\qquad
\text{for every }z\in[0,p).
\]
Then there are a submeasure $\beta'\leq\beta$ with
$\beta'([0,p))=\alpha([0,p))$ and a finite measure $\Gamma$ on
$[0,p)^2$ whose first marginal is $\alpha$, whose second marginal is
$\beta'$, and whose support is contained in
\[
\{(v,v')\in[0,p)^2:v'\geq v\}.
\]
\end{lemma}

\begin{proof}
Let $m_\alpha=\alpha([0,p))$ and $m_\beta=\beta([0,p))$.
The inequality at $z=0$ gives $m_\beta\geq m_\alpha$.
If $m_\alpha=0$, take $\beta'=0$ and $\Gamma=0$, and the conclusion follows.
Otherwise, define
\[
\widetilde\alpha
:=
\alpha+(m_\beta-m_\alpha)\delta_0.
\]
The measures $\widetilde\alpha$ and $\beta$ have the same total mass, and
\[
\beta([z,p))\geq\widetilde\alpha([z,p))
\qquad
\text{for every }z\in[0,p).
\]
Now, define the probability measures
\[
P:=\frac{\widetilde\alpha}{m_\beta},
\qquad
Q:=\frac{\beta}{m_\beta},
\]
and their cumulative distribution functions $F_P$ and $F_Q$. 
Then,
\[
F_Q(t)\leq F_P(t)
\qquad\text{for every }t\in[0,p).
\]
For $u\in(0,1)$, define
\[
q_P(u):=\inf\{t\in[0,p):F_P(t)\geq u\},
\qquad
q_Q(u):=\inf\{t\in[0,p):F_Q(t)\geq u\}.
\]
The inequality $F_Q\leq F_P$ implies $q_Q(u)\geq q_P(u)$ for all $u\in (0,1).$
Let $U$ be uniformly distributed on $(0,1)$, and set
\[
V:=q_P(U),
\qquad
V':=q_Q(U).
\]
Then $V$ has distribution $P$, $V'$ has distribution $Q$,
and $V'\geq V$ almost surely.

Define a finite measure on $[0,p)^2$ by
\[
\widetilde\Gamma(E)
:=m_\beta\Pr[(V,V')\in E].
\]
Its first marginal is $m_\beta P=\widetilde\alpha$,
its second marginal is $m_\beta Q=\beta$, and it assigns
zero mass to $\{(v,v'):v'<v\}$.

Since $\alpha\leq \widetilde\alpha$ and $\alpha$ is absolutely continuous with respect to
$\widetilde\alpha$, by the Radon--Nikodym theorem, there exists a Borel measurable
function $r:[0,p)\to[0,1]$ representing $\dd\alpha/\dd\widetilde\alpha$ such that
\[
\alpha(E)=\int_E r(v)\dd\widetilde\alpha(v).
\]
Define a finite Borel measure $\Gamma$ on $[0,p)^2$ by
\[
\Gamma(D)
:=
\int_D r(v)\dd\widetilde\Gamma(v,v').
\]
Since the first marginal of $\widetilde\Gamma$ is
$\widetilde\alpha$, for every Borel set $E\subseteq[0,p)$,
\[
\begin{aligned}
\Gamma(E\times[0,p))
&=
\int_{[0,p)^2}\mathbf1_E(v)r(v)
\dd\widetilde\Gamma(v,v')\\
&=
\int_E r(v)\dd\widetilde\alpha(v)
=\alpha(E).
\end{aligned}
\]
Thus the first marginal of $\Gamma$ is $\alpha$.
Define its second marginal $\beta'$ by
\[
\beta'(E):=\Gamma([0,p)\times E).
\]
Because $0\leq r\leq1$, we have
\[
\begin{aligned}
\beta'(E)
&=
\int_{[0,p)^2}\mathbf1_E(v')r(v)
\dd\widetilde\Gamma(v,v')\\
&\leq
\int_{[0,p)^2}\mathbf1_E(v')
\dd\widetilde\Gamma(v,v')
=\beta(E).
\end{aligned}
\]
Hence $\beta'\leq\beta$. Moreover, $\beta'([0,p))
=\Gamma([0,p)^2)
=\alpha([0,p))
=m_\alpha.$

Finally, let
\[
D_-:=\{(v,v')\in[0,p)^2:v'<v\}.
\]
Since $\widetilde\Gamma(D_-)=0$, we have $\Gamma(D_-)=0$.
The set
$
\{(v,v')\in[0,p)^2:v'\geq v\}
$
is closed relative to $[0,p)^2$ and has full $\Gamma$-measure.
Therefore the support of $\Gamma$, taken relative to
$[0,p)^2$, is contained in this set.
This completes the proof.
\end{proof}

\begin{lemma}[Revenue along one uniform branch]
\label{lem:uniform-branch-revenue}
Fix
\[
0\leq\eta_-<\eta_+\leq\frac12,
\qquad
0<u_-<u_+.
\]
For $z\geq0$, let
\begin{align*}
Q_{\eta_-,\eta_+}(z)
&:=
\int_{\eta_-}^{\eta_+}\int_{u_-}^{u_+}
\mathbf1\{\sigma\eta\geq z\}\dd\sigma\dd\eta,\\
R_{\eta_-,\eta_+}(z)
&:=
zQ_{\eta_-,\eta_+}(z).
\end{align*}
Set
\[
z_c
:=
\eta_+\max\left\{u_-,\frac{u_+}{\sqrt e}\right\}.
\]
Then $R_{\eta_-,\eta_+}$ is concave on $[0,z_c]$ and is strictly
decreasing on $[z_c,u_+\eta_+]$.
\end{lemma}

\begin{proof}
For $z>0$, define
\[
L(z):=\max\left\{\eta_-,\frac z{u_+}\right\},
\qquad
U(z):=\min\left\{\eta_+,\frac z{u_-}\right\}.
\]
Integrating first with respect to $\sigma$, whenever $L(z)<U(z)$,
we obtain
\[
Q_{\eta_-,\eta_+}(z)
=
\int_{L(z)}^{U(z)}
\left(u_+-\frac z\eta\right)\dd\eta
+(u_+-u_-)(\eta_+-U(z)).
\]
At any $z>0$ such that $L(z)<U(z)$ and both $L$ and $U$
are differentiable, we have
\begin{align*}
Q_{\eta_-,\eta_+}'(z)
={}&
-\int_{L(z)}^{U(z)}\frac{\dd\eta}{\eta}\\
&+\left(u_+-\frac z{U(z)}\right)U'(z)
-\left(u_+-\frac z{L(z)}\right)L'(z)
-(u_+-u_-)U'(z).
\end{align*}
All boundary terms cancel.
Indeed, either $L=\eta_-$ and $L'=0$, or $L=z/u_+$ and
$u_+-z/L=0$.
Similarly, either $U=\eta_+$ and $U'=0$, or $U=z/u_-$ and
$u_+-z/U=u_+-u_-$.
Thus
\[
Q_{\eta_-,\eta_+}'(z)
=
-\int_{L(z)}^{U(z)}\frac{\dd\eta}{\eta}
=
-\log\frac{U(z)}{L(z)}.
\]

If $L(z)>U(z)$, then either $z<u_-\eta_-$ or
$z>u_+\eta_+$.
In the former case,
$Q_{\eta_-,\eta_+}(z)=(\eta_+-\eta_-)(u_+-u_-)$;
in the latter case, $Q_{\eta_-,\eta_+}(z)=0$.
Thus $Q_{\eta_-,\eta_+}'(z)=0$ whenever $L(z)>U(z)$.

It can be checked directly that $Q_{\eta_-,\eta_+}$
is continuous on $(0,\infty)$. At any $z>0$ where the formula for $L$ or $U$ changes
and $L(z)<U(z)$, continuity of $L$ and $U$ implies that
the limits of $Q_{\eta_-,\eta_+}'$ from both sides are equal.
At any $z>0$ where $L(z)=U(z)$, these values are
positive. Hence, as the price approaches $z$ from the
region $L<U$, the ratio $U/L$ tends to one, and
$-\log(U/L)$ tends to zero. This equals the derivative
on the other side, where $Q_{\eta_-,\eta_+}$ is constant.
Since $Q_{\eta_-,\eta_+}$ is continuous, $Q_{\eta_-,\eta_+}$ is continuously
differentiable on $(0,\infty)$, with
\[
Q_{\eta_-,\eta_+}'(z)
=
\begin{cases}
-\log\!\dfrac{U(z)}{L(z)},&L(z)<U(z),\\[2mm]
0,&L(z)\geq U(z).
\end{cases}
\]

Since $R_{\eta_-,\eta_+}(z)=zQ_{\eta_-,\eta_+}(z)$,
differentiating twice on the region $L<U$, except at
the finitely many points where the formula for $L$ or $U$
changes, gives
\[
R_{\eta_-,\eta_+}''(z)
=
2Q_{\eta_-,\eta_+}'(z)
+zQ_{\eta_-,\eta_+}''(z)
=
-2\log\frac{U(z)}{L(z)}
-z\frac{U'(z)}{U(z)}
+z\frac{L'(z)}{L(z)}.
\]
Substituting the possible expressions for $L$ and $U$ gives
\[
R_{\eta_-,\eta_+}''(z)=
\begin{cases}
-2\log(\eta_+/\eta_-),
&L=\eta_-,\ U=\eta_+,\\[1mm]
-1-2\log\!\bigl(z/(u_-\eta_-)\bigr),
&L=\eta_-,\ U=z/u_-,\\[1mm]
-2\log(u_+/u_-),
&L=z/u_+,\ U=z/u_-,\\[1mm]
1-2\log\!\bigl(u_+\eta_+/z\bigr),
&L=z/u_+,\ U=\eta_+.
\end{cases}
\]
Note that the first three expressions are nonpositive whenever they apply. For the fourth case, suppose first that $u_-\geq u_+/\sqrt e$.
Then $z_c=u_-\eta_+$, and $U=\eta_+$ requires $z\geq z_c$,
so this case does not occur for $0<z<z_c$.
If instead $u_-<u_+/\sqrt e$, then $z_c=u_+\eta_+/\sqrt e$,
and for $0<z<z_c$,
\[
1-2\log\frac{u_+\eta_+}{z}<0.
\]
On intervals where $L>U$, $Q_{\eta_-,\eta_+}$ is constant,
so $R_{\eta_-,\eta_+}''=0$.

Thus $R_{\eta_-,\eta_+}''\leq0$ on $(0,z_c)$ except at
finitely many points.
Since $Q_{\eta_-,\eta_+}$ is continuously differentiable
on $(0,\infty)$, $R_{\eta_-,\eta_+}'$ is continuous there.
Hence $R_{\eta_-,\eta_+}'$ is nonincreasing on $(0,z_c)$,
and $R_{\eta_-,\eta_+}$ is concave on this interval.
Moreover,
\[
0\leq R_{\eta_-,\eta_+}(z)
\leq z(\eta_+-\eta_-)(u_+-u_-),
\]
so $R_{\eta_-,\eta_+}(z)\to0=R_{\eta_-,\eta_+}(0)$
as $z\downarrow0$.
By continuity, the concavity extends to $[0,z_c]$.

It remains to prove strict decrease on $[z_c,u_+\eta_+]$.
For $z_c\leq z<u_+\eta_+$, we have
$z\geq u_-\eta_+$ and hence $U(z)=\eta_+$.
Therefore,
\begin{align*}
R_{\eta_-,\eta_+}'(z)
&=Q_{\eta_-,\eta_+}(z)+zQ_{\eta_-,\eta_+}'(z)\\
&=
\int_{L(z)}^{\eta_+}
\left(u_+-\frac z\eta\right)\dd\eta
-z\int_{L(z)}^{\eta_+}\frac{\dd\eta}{\eta}\\
&=
\int_{L(z)}^{\eta_+}
\left(u_+-\frac{2z}{\eta}\right)\dd\eta.
\end{align*}
For every $\eta\in[L(z),\eta_+]$,
\[
\frac z\eta
\geq\frac z{\eta_+}
\geq
\max\left\{u_-,\frac{u_+}{\sqrt e}\right\}
>\frac{u_+}{2}.
\]
Thus the integrand is strictly negative.
Since $z<u_+\eta_+$ and $\eta_-<\eta_+$, we also have
$L(z)<\eta_+$, so the integration interval has positive length.
Consequently, $R_{\eta_-,\eta_+}'(z)<0$ for
$z_c\leq z<u_+\eta_+$.
Together with continuity at $u_+\eta_+$, this proves that
$R_{\eta_-,\eta_+}$ is strictly decreasing on
$[z_c,u_+\eta_+]$.
\end{proof}

\begin{proof}[Proof of Proposition~\ref{prop:uniform-binary-matching}]
We verify the characterization by comparing the positive and negative
parts of $\kappa_f$ on the buyer and nonbuyer regions.

\smallskip\noindent\emph{Regularity and the transformed measure.}
Write
\[
\mu_-:=\underline\mu,
\qquad
\mu_+:=\overline\mu,
\qquad
u_-:=\underline u,
\qquad
u_+:=\overline u,
\qquad
C_0:=\frac1{(\mu_+-\mu_-)(u_+-u_-)}.
\]

Write
\[
x(\mu,u)=u\zeta(\mu),
\qquad
\zeta(\mu):=
\begin{pmatrix}
0 & 1-\mu\\
\mu & 0
\end{pmatrix},
\]
where rows index states and columns index actions, both in the
order $0,1$.
The support is
\[
X
=
\left\{
x\in\R_+^{|\Omega|\times|A|}:
x_{0,0}=x_{1,1}=0,\quad
u_-\leq x_{0,1}+x_{1,0}\leq u_+,\quad
\mu_-\leq
\frac{x_{1,0}}{x_{0,1}+x_{1,0}}
\leq\mu_+
\right\}.
\]
All the restrictions defining $X$ are linear after clearing
the positive denominator $x_{0,1}+x_{1,0}$.
Hence $X$ is convex, and
\[
\mathcal L=\operatorname{aff}(X)
=
\left\{
x\in\R^{|\Omega|\times|A|}:
x_{0,0}=x_{1,1}=0
\right\}.
\]
In particular, $\mathbf0\in\mathcal L$ and $\dim\mathcal L=2$.
The Jacobian determinant of the map
$(\mu,u)\mapsto(x_{0,1},x_{1,0})=(u(1-\mu),u\mu)$ is
\[
\det
\begin{pmatrix}
-u & 1-\mu\\
u & \mu
\end{pmatrix}
=-u.
\]
Since $(\mu,u)$ has joint density $C_0$ and
$u=x_{0,1}+x_{1,0}$, the distribution $F$ of $x(\mu,u)$ has density, with respect to Lebesgue measure
on $\mathcal L$,
\[
f(x)=\frac{C_0}{x_{0,1}+x_{1,0}}.
\]
Since $x_{0,1}+x_{1,0}\geq u_->0$ on $X$, this density
extends to a continuously differentiable function on an
open neighborhood of $X$ relative to $\mathcal L$.

We next check the regularity assumptions on the distribution
of $V_{\FI}$.
Set $\eta=\min\{\mu,1-\mu\}$, so that $V_{\FI}=u\eta$.
We distinguish three cases.

\begin{enumerate}
\item If $\mu_+\leq1/2$, then $\eta=\mu$ throughout the
belief interval. Set
\[
\mathcal J:=\{L\},
\qquad
J_L:=[\mu_-,\mu_+],
\qquad
\bar\eta:=\mu_+.
\]

\item If $\mu_-\geq1/2$, then $\eta=1-\mu$ throughout
the belief interval. Set
\[
\mathcal J:=\{R\},
\qquad
J_R:=[1-\mu_+,1-\mu_-],
\qquad
\bar\eta:=1-\mu_-.
\]

\item If $\mu_-<1/2<\mu_+$, use $\eta=\mu$ on the left
of $1/2$ and $\eta=1-\mu$ on the right. Set
\[
\mathcal J:=\{L,R\},
\qquad
J_L:=[\mu_-,1/2],
\qquad
J_R:=[1-\mu_+,1/2],
\qquad
\bar\eta:=1/2.
\]
\end{enumerate}

In each case, it follows that
\[
J_j=[\eta_j,\bar\eta]
\qquad\text{for }j\in\mathcal J,
\]
where $\eta_j$ is the lower endpoint of $J_j$.

Since $\eta=\mu$ for $\mu\leq1/2$ and $\eta=1-\mu$
for $\mu\geq1/2$, the absolute value of the derivative
is one on each part. Hence the joint density of $(\eta,u)$ is
\[
C_0\sum_{j\in\mathcal J}\mathbf1_{J_j}(\eta)
\mathbf1_{[u_-,u_+]}(u).
\]
The change of variables $v=u\eta$ gives the joint density
of $(\eta,v)$ as
\[
\frac{C_0}{\eta}
\sum_{j\in\mathcal J}\mathbf1_{J_j}(\eta)
\mathbf1_{[u_-,u_+]}\left(\frac v\eta\right),
\qquad \eta>0.
\]
For $v>0$, the condition $u_-\leq v/\eta\leq u_+$
is equivalent to $v/u_+\leq\eta\leq v/u_-$.
Thus, integrating over $\eta$, we obtain the density of
$V_{\FI}=u\eta$:
\[
g_V(v)
=
C_0\sum_{j\in\mathcal J}
\int_{\max\{\eta_j,v/u_+\}}^{\min\{\bar\eta,v/u_-\}}
\frac{\dd\eta}{\eta},
\qquad v>0,
\]
where each integral is taken to be zero if its lower limit
is greater than or equal to its upper limit. Note that $g_V$ is continuous on $(0,\infty)$.

We next show that the lowest possible value of full information,
\[
\underline v
=\min_{x\in X}V_{\FI}(x)
=u_-\min\{\mu_-,1-\mu_+\},
\]
is not an optimal posted price.
If $\underline v=0$, price zero earns zero revenue,
whereas $V_{\FI}>0$ almost surely implies that some
positive price earns positive revenue. If $\underline v>0$, continuity of $g_V$ and
$g_V(\underline v)=0$ imply
\[
0\leq
\Pp[V_{\FI}<\underline v+\varepsilon]
=
\int_{\underline v}^{\underline v+\varepsilon}g_V(v)\dd v
\leq
\varepsilon
\sup_{v\in[\underline v,\underline v+\varepsilon]}g_V(v)
=o(\varepsilon).
\]
Recall that $\rho(p)=p\Pp[V_{\FI}\geq p]$.
Since $V_{\FI}\geq\underline v$ almost surely,
$\rho(\underline v)=\underline v$.
Therefore,
\[
\begin{aligned}
\rho(\underline v+\varepsilon)-\rho(\underline v)
&=(\underline v+\varepsilon)(1-o(\varepsilon))-\underline v\\
&=\varepsilon-(\underline v+\varepsilon)o(\varepsilon)\\
&>0
\end{aligned}
\]
for all sufficiently small $\varepsilon>0$.
Thus $\underline v$ is not an optimal posted price,
and all assumptions of Theorem~\ref{thm:characterization} hold.

We now compute $\kappa_f$ using
\eqref{eq:transformed-measure-sets}.
Since
\[
f(x)=\frac{C_0}{x_{0,1}+x_{1,0}},
\]
we have
\[
x\cdot\nabla_{\mathcal L}f(x)
=
-\frac{C_0(x_{0,1}+x_{1,0})}
{(x_{0,1}+x_{1,0})^2}
=-f(x).
\]
Since $d=2$, we have
\[
x\cdot\nabla_{\mathcal L}f(x)+(d+1)f(x)
=-f(x)+3f(x)=2f(x).
\]
Thus the last term in
\eqref{eq:transformed-measure-sets} is
\[
-2\int_{Z\cap X}f(x)\dd x.
\]
Using $x=u\zeta(\mu)$, whose Jacobian has absolute value $u$,
we obtain
\[
\begin{aligned}
-2\int_{Z\cap X}f(x)\dd x
&=
-2\int_{\mu_-}^{\mu_+}\int_{u_-}^{u_+}
\mathbf1_Z\bigl(u\zeta(\mu)\bigr)
\frac{C_0}{u}\,u\dd u\dd\mu\\
&=
-2C_0\int_{\mu_-}^{\mu_+}\int_{u_-}^{u_+}
\mathbf1_Z\bigl(u\zeta(\mu)\bigr)
\dd u\dd\mu.
\end{aligned}
\]

On the boundary segments where $\mu=\mu_-$ or $\mu=\mu_+$,
the vector $x=u\zeta(\mu)$ is parallel to the segment
and hence perpendicular to its normal.
Thus $x\cdot n_X(x)=0$ on these segments, except at the corners.
On the segments where $u=u_+$ and $u=u_-$, respectively,
\[
x\cdot n_X(x)=\frac{u_+}{\sqrt2},
\qquad
x\cdot n_X(x)=-\frac{u_-}{\sqrt2}.
\]
Since $\dd\sigma_X=\sqrt2\,u\dd\mu$ and $f(x)=C_0/u$,
the boundary term is
\[
C_0\int_{\mu_-}^{\mu_+}
\left[
u_+\mathbf1_Z\bigl(u_+\zeta(\mu)\bigr)
-u_-\mathbf1_Z\bigl(u_-\zeta(\mu)\bigr)
\right]\dd\mu.
\]
Combining this with the interior term gives, for every
Borel set $Z\subseteq X_0$,
\begin{equation}
\begin{split}
\kappa_f(Z)
={}&
\mathbf1_{\{\mathbf0\in Z\}}\\
&+
C_0\int_{\mu_-}^{\mu_+}
\left[
u_+\mathbf1_Z\bigl(u_+\zeta(\mu)\bigr)
-u_-\mathbf1_Z\bigl(u_-\zeta(\mu)\bigr)
\right]\dd\mu\\
&-
2C_0\int_{\mu_-}^{\mu_+}\int_{u_-}^{u_+}
\mathbf1_Z\bigl(u\zeta(\mu)\bigr)
\dd u\dd\mu.
\end{split}
\label{eq:uniform-binary-kappa}
\end{equation}

Fix $p\in\mathcal P^*$.  Since $p$ is interior and $g_V$ is continuous
there, the posted-revenue function is differentiable at $p$, and the
first-order condition gives $\rho'(p)=0$.
Equation~\eqref{eq:posted-derivatives} and
$\kappa_f(X_0)=0$ then give
\begin{equation}
\kappa_f(B_p)=0,
\qquad
\kappa_f(N_p)=0.
\label{eq:uniform-regional-zero-mass}
\end{equation}

\smallskip\noindent\emph{Buyer-side comparison.}
For each $u\in[u_-,u_+]$, let $I_u$ be the set of prior
probabilities $\mu$ for which the buyer purchases full
information at price $p$:
\[
I_u
:=
\{\mu\in[\mu_-,\mu_+]:u\min\{\mu,1-\mu\}\geq p\}
=
[\mu_-,\mu_+]\cap
\left[\frac pu,1-\frac pu\right],
\]
where the last interval is understood as empty when $p/u>1/2$.
Since $p>0$, the origin does not belong to $B_p$.
By the definition of $I_u$,
\[
\int_{\mu_-}^{\mu_+}
\mathbf1_{B_p}\bigl(u\zeta(\mu)\bigr)\dd\mu
=|I_u|,
\]
where $|I_u|$ denotes the length of $I_u$.
Thus, setting $Z=B_p$ in \eqref{eq:uniform-binary-kappa}
and using $\kappa_f(B_p)=0$ from
\eqref{eq:uniform-regional-zero-mass}, we obtain
\[
0
=
C_0\left[
u_+|I_{u_+}|
-u_-|I_{u_-}|
-2\int_{u_-}^{u_+}|I_u|\dd u
\right].
\]
Rearranging gives
\begin{equation}
u_+|I_{u_+}|
=
u_-|I_{u_-}|
+
2\int_{u_-}^{u_+}|I_u|\dd u.
\label{eq:uniform-buyer-mass-balance}
\end{equation}
Because $p<\overline v$, the interval $I_{u_+}$ has positive length.
Whenever $I_u$ has positive length, write $I_u=[L_u,U_u]$ and define
$S_u:I_{u_+}\to I_u$ by
\[
S_u(t)
:=
L_u+
\frac{U_u-L_u}{U_{u_+}-L_{u_+}}
(t-L_{u_+}).
\]
For every $t\in I_{u_+}$,
\begin{equation}
u S_u(t)\leq u_+t,
\qquad
u\bigl[1-S_u(t)\bigr]\leq u_+(1-t).
\label{eq:uniform-buyer-coordinate-order}
\end{equation}
To prove these inequalities, it suffices to check them at
$t=L_{u_+}$ and $t=U_{u_+}$ as the difference between the
right-hand side and the left-hand side of each inequality
is affine in $t$.
Since $S_u(L_{u_+})=L_u$ and $S_u(U_{u_+})=U_u$,
the required endpoint inequalities are
\begin{align*}
u L_u
&=
\max\{u\mu_-,p\}
\leq
\max\{u_+\mu_-,p\}
=
u_+L_{u_+},\\
u U_u
&=
\min\{u\mu_+,u-p\}
\leq
\min\{u_+\mu_+,u_+-p\}
=
u_+U_{u_+},\\
u(1-L_u)
&=
\min\{u(1-\mu_-),u-p\}
\leq
\min\{u_+(1-\mu_-),u_+-p\}
=
u_+(1-L_{u_+}),\\
u(1-U_u)
&=
\max\{u(1-\mu_+),p\}
\leq
\max\{u_+(1-\mu_+),p\}
=
u_+(1-U_{u_+}).
\end{align*}
Thus
\[
u\zeta\bigl(S_u(t)\bigr)
\leq
u_+\zeta(t)
\]
coordinatewise.

If $x\leq x'$, then each sum
$\sum_{\omega\in\Omega}y_{\omega a}x_{\omega a'}$
is no larger than the corresponding sum with $x'$,
since $y_{\omega a}\geq0$.
Taking the minimum over $a'$ and then summing over $a$
gives $c_B(x,y)\leq c_B(x',y)$ for every $y\in Y$.
Thus any $c_B$-concave function $\varphi$ satisfies
\[
\varphi(x)
=\inf_{y\in Y}\{c_B(x,y)-\psi(y)\}
\leq
\inf_{y\in Y}\{c_B(x',y)-\psi(y)\}
=\varphi(x').
\]
Applying this to the inequality above gives
\[
\varphi\bigl(u\zeta(S_u(t))\bigr)
\leq
\varphi\bigl(u_+\zeta(t)\bigr).
\]
Since the change of variables $\mu=S_u(t)$ gives
\[
\dd\mu
=
\frac{U_u-L_u}{U_{u_+}-L_{u_+}}\dd t
=
\frac{|I_u|}{|I_{u_+}|}\dd t,
\]
we obtain
\begin{align*}
\int_{I_u}\varphi\bigl(u\zeta(\mu)\bigr)\dd\mu
&=
\frac{|I_u|}{|I_{u_+}|}
\int_{I_{u_+}}
\varphi\bigl(u\zeta(S_u(t))\bigr)\dd t\\
&\leq
\frac{|I_u|}{|I_{u_+}|}
\int_{I_{u_+}}
\varphi\bigl(u_+\zeta(t)\bigr)\dd t.
\end{align*}

If $I_u$ is empty or a singleton, then $|I_u|=0$ and
the integral over $I_u$ is zero.
Thus the resulting inequality
\[
\int_{I_u}\varphi\bigl(u\zeta(\mu)\bigr)\dd\mu
\leq
\frac{|I_u|}{|I_{u_+}|}
\int_{I_{u_+}}\varphi\bigl(u_+\zeta(t)\bigr)\dd t
\]
holds for every $u\in[u_-,u_+]$.

Since $\mathbf0\notin B_p$, \eqref{eq:uniform-binary-kappa}
gives
\[
\begin{aligned}
\int_{B_p}\varphi(x)\dd\kappa_f(x)
=C_0\Bigg[
&u_+\int_{I_{u_+}}
\varphi\bigl(u_+\zeta(\mu)\bigr)\dd\mu\\
&-u_-\int_{I_{u_-}}
\varphi\bigl(u_-\zeta(\mu)\bigr)\dd\mu\\
&-2\int_{u_-}^{u_+}\int_{I_u}
\varphi\bigl(u\zeta(\mu)\bigr)\dd\mu\dd u
\Bigg].
\end{aligned}
\]
Applying the inequality above to the two subtracted terms,
we obtain
\[
\begin{aligned}
\int_{B_p}\varphi(x)\dd\kappa_f(x)
\geq{}&
C_0\left[
u_+
-\frac{u_-|I_{u_-}|+
2\int_{u_-}^{u_+}|I_u|\dd u}{|I_{u_+}|}
\right]
\int_{I_{u_+}}\varphi\bigl(u_+\zeta(t)\bigr)\dd t\\
={}&0,
\end{aligned}
\]
where the equality follows from
\eqref{eq:uniform-buyer-mass-balance}.
This proves \eqref{eq:buyer-condition}.

\smallskip\noindent\emph{Nonbuyer-side comparison.}
Here we first match full-information values within each branch, then
lift that matching to types.  The key is that branch revenue concavity
provides the tail inequalities required by
Lemma~\ref{lem:monotone-matching-slack}.  Retain the branch collection
$\mathcal J$, and attach to each interval
$J_j=[\eta_j,\bar\eta]$ its orientation
$\iota_j\in\{L,R\}$.  On either branch, the full-information value is
$\sigma\eta$.  Apart from the common positive constant $C_0$, the branch
contribution to posted-price revenue is
\[
R_j(z)
:=
z\int_{\eta_j}^{\bar\eta}\int_{u_-}^{u_+}
\mathbf1\{\sigma\eta\geq z\}\dd\sigma\dd\eta.
\]
Lemma~\ref{lem:uniform-branch-revenue} applies to every branch with the
same cutoff
\[
z_c
=
\bar\eta
\max\left\{u_-,\frac{u_+}{\sqrt e}\right\}.
\]
Each $R_j$ is concave on $[0,z_c]$ and strictly decreasing on
$[z_c,u_+\bar\eta]$.  Since
\[
\rho(z)=C_0\sum_{j\in\mathcal J}R_j(z)
\]
and the maximal posted revenue is positive, no maximizer can exceed
$z_c$.  Consequently, for every $p\in\mathcal P^*$,
\begin{equation}
R_j'(z)\geq R_j'(p)
\qquad
\text{for every }0<z<p
\label{eq:uniform-branch-derivative-order}
\end{equation}
and every branch $j$.

After factoring out $C_0$ from the boundary and interior terms of
\eqref{eq:uniform-binary-kappa}, let $\mathfrak a_j$ be the positive
outer-boundary measure for branch $j$, restricted to $N_p$.
Let $\mathfrak b_j$ be the positive measure obtained by reversing the
signs of the corresponding inner-boundary and interior contributions,
again restricted to $N_p$. Thus $\mathfrak a_j$ places mass
$u_+\dd\eta$ on $x^{\iota_j}(\eta,u_+)$, while $\mathfrak b_j$ places
mass $u_-\dd\eta$ on $x^{\iota_j}(\eta,u_-)$ and mass
$2\dd\eta\dd\sigma$ on $x^{\iota_j}(\eta,\sigma)$.

Let $\alpha_j$ and $\beta_j$ be their pushforwards under
$V_{\FI}=\sigma\eta$.  Explicitly, for Borel $E\subseteq[0,p)$,
\begin{align*}
\alpha_j(E)
&=
u_+\int_{\eta_j}^{\bar\eta}
\mathbf1\{u_+\eta<p,\ u_+\eta\in E\}\dd\eta,\\
\beta_j(E)
&=
u_-\int_{\eta_j}^{\bar\eta}
\mathbf1\{u_-\eta<p,\ u_-\eta\in E\}\dd\eta\\
&\quad
+
2\int_{u_-}^{u_+}\int_{\eta_j}^{\bar\eta}
\mathbf1\{\sigma\eta<p,\ \sigma\eta\in E\}\dd\eta\dd\sigma.
\end{align*}
To see how revenue derivatives encode these masses, integrate first
with respect to the stake.  For each $\eta$, the contribution to
$R_j'(z)$ is $u_+-u_-$ if all stakes buy, $u_+-2z/\eta$ if only
some buy, and zero if none buy.  Equivalently,
\[
\begin{split}
R_j'(z)=\int_{\eta_j}^{\bar\eta}\Bigl[
&-u_+\mathbf1\{u_+\eta\geq z\}
+u_-\mathbf1\{u_-\eta\geq z\}\\
&+2\int_{u_-}^{u_+}\mathbf1\{\sigma\eta\geq z\}\dd\sigma
\Bigr]\dd\eta.
\end{split}
\]
All threshold sets have zero mass in these integrals.
Subtracting the expression at $p$ from that at $z$ restricts the
indicators to $[z,p)$, and hence gives
\[
(\alpha_j-\beta_j)([z,p))
=
-R_j'(z)+R_j'(p).
\]
Therefore,
\[
\beta_j([z,p))-\alpha_j([z,p))
=
R_j'(z)-R_j'(p)
\geq0
\qquad
(0<z<p).
\]
Both value measures assign zero mass to $\{0\}$.  Hence taking the
right limit as $z\downarrow0$ gives the same inequality at $z=0$.
Lemma~\ref{lem:monotone-matching-slack} yields a submeasure
$\beta_j'\leq\beta_j$ and a coupling $\Gamma_j$ of $\alpha_j$ and
$\beta_j'$ supported on
\[
\{(v,v')\in[0,p)^2:v'\geq v\}.
\]

We now lift this value coupling to the branch type space.  A source point
with value $v$ is the unique outer-boundary point
\[
(\eta,\sigma)=\left(\frac v{u_+},u_+\right).
\]
Disintegrate $\mathfrak b_j$ conditional on its value
$v'=V_{\FI}(x')$.  Draw $(v,v')$ according to $\Gamma_j$, take the
unique outer-boundary source of value $v$, and draw the target from
this conditional distribution at $v'$.  This constructs a coupling
$\widetilde\Gamma_j$ with first marginal $\mathfrak a_j$.
Write $\mathfrak b_j'$ for its second marginal.  Because the value
marginal $\beta_j'$ is a submeasure of $\beta_j$ and the same conditional
distributions are used, $\mathfrak b_j'\leq\mathfrak b_j$.
The conditional distributions exist because the type space is a Borel
subset of a finite-dimensional Euclidean space.  Any exceptional
$\beta_j$-null set is also $\beta_j'$-null, so it does not affect the
construction.

At $\widetilde\Gamma_j$-almost every coupled pair, the source has
$\sigma=u_+$ and
\[
\eta'
=
\frac{v'}{\sigma'}
\geq
\frac{v'}{u_+}
\geq
\frac v{u_+}
=
\eta,
\qquad
\sigma'\eta'=v'\geq v=u_+\eta.
\]
The set $\eta=0$ has zero mass, as noted above, so
Lemma~\ref{lem:binary-branch-order} applies almost everywhere.
It implies $c_N(x',y)\geq c_N(x,y)$ for every $y\in Y$ at each
such coupled pair.  Notice that the target stake may be smaller:
the lemma needs the two displayed inequalities, not $\sigma'\geq\sigma$.

Let $\varphi$ be $(-c_N)$-concave.  Subtracting the constant
$\varphi(\mathbf0)$ does not affect the desired integral by
\eqref{eq:uniform-regional-zero-mass}, so assume
$\varphi(\mathbf0)=0$.  By the definition of $(-c_N)$-concavity,
\[
g:=-\varphi
=
\sup_{y\in Y}\{c_N(\cdot,y)+\psi(y)\}
\]
for some $\psi:Y\to\R\cup\{-\infty\}$.
Since $c_N(\mathbf0,y)=0$ and $g(\mathbf0)=0$, we have
$\sup_y\psi(y)=0$.  Nonnegativity of $c_N$ therefore gives $g\geq0$.
Terms with $\psi(y)=-\infty$ do not affect the supremum.
The experiment-value order implies $g(x')\geq g(x)$
for every coupled pair outside a null set.  Using the two marginals of
the lifted coupling gives
\[
\int g\dd\mathfrak b_j'
\geq
\int g\dd\mathfrak a_j.
\]
Since $\mathfrak b_j'\leq\mathfrak b_j$ and $g\geq0$,
\[
\int g\dd\mathfrak b_j
\geq
\int g\dd\mathfrak a_j.
\]
By construction,
\[
\left.\kappa_f\right|_{N_p}
=
\delta_{\mathbf0}
+
C_0\sum_{j\in\mathcal J}
(\mathfrak a_j-\mathfrak b_j).
\]
The atom at $\mathbf0$ contributes zero because $g(\mathbf0)=0$.
Since $\varphi=-g$, summing the branch inequalities with their signs
in $\kappa_f$ gives
\[
\int_{N_p}\varphi\,\dd\kappa_f
=C_0\sum_{j\in\mathcal J}
\left(\int g\,\dd\mathfrak b_j-\int g\,\dd\mathfrak a_j\right)
\geq0.
\]
This is \eqref{eq:nonbuyer-condition}.  Both conditions of
Theorem~\ref{thm:characterization} hold, so posted pricing at $p$ is
revenue optimal.
\end{proof}

\section{Proof of Proposition~\ref{prop:two-binary-problems}}\label{app:two-binary-problems}
\begin{proof}[Proof of Proposition~\ref{prop:two-binary-problems}]
Let $\Omega=A=\{0,1\}^2$.
Let $x(u_1,u_2)$ denote the loss vector induced by type
$(u_1,u_2)$.
Since each state has the prior probability $1/4$, the
definition of the loss vector gives
\[
x(u_1,u_2)_{\omega a}
=
\frac14
\left[
u_1\mathbf1\{a_1\neq\omega_1\}
+
u_2\mathbf1\{a_2\neq\omega_2\}
\right]
\qquad
\text{for every }\omega,a\in\{0,1\}^2.
\]
The map $(u_1,u_2)\mapsto x(u_1,u_2)$ is linear and
one-to-one. Hence
\[
X=\{x(u_1,u_2):(u_1,u_2)\in[0,1]^2\}
\]
is convex, and
\[
\mathcal L:=\operatorname{aff}(X)
=
\{x(u_1,u_2):(u_1,u_2)\in\R^2\}.
\]
In particular, $\mathbf0\in\mathcal L$ and
$\dim\mathcal L=2$.
Since $(u_1,u_2)$ is uniform on $[0,1]^2$ and the map
$(u_1,u_2)\mapsto x(u_1,u_2)$ is linear and one-to-one,
the distribution $F$ of $x(u_1,u_2)$ has a constant
density $f$ on $X$ with respect to Lebesgue measure
on $\mathcal L$.
This density extends to a constant function on $\mathcal L$.

For any fixed action, each component is predicted
incorrectly with probability $1/2$. Thus
\[
V_{\FI}(x(u_1,u_2))=\frac{u_1+u_2}{2}.
\]
Since $u_1$ and $u_2$ are independent and uniform on
$[0,1]$, this value has density
\[
g_V(v)=
\begin{cases}
4v,&0\leq v\leq1/2,\\
4(1-v),&1/2<v\leq1,\\
0,&\text{otherwise}.
\end{cases}
\]
In particular, its distribution is absolutely continuous
and its density is continuous on $(0,1)$.
Its lower endpoint is zero. Price zero earns zero revenue,
whereas, for example, price $1/2$ earns positive revenue.
Thus all assumptions of
Theorem~\ref{thm:characterization} hold.

We next apply \eqref{eq:transformed-measure} to a
continuous function $\varphi$ on $X_0$.
Since $f$ is constant and $d=2$,
\[
x\cdot\nabla_{\mathcal L}f(x)+(d+1)f(x)=3f(x).
\]
Moreover, the change of variables $x=x(u_1,u_2)$ gives
\[
f(x)\dd x=\dd u_1\dd u_2.
\]
Thus the interior term is
\[
-3\int_X\varphi(x)f(x)\dd x
=
-3\int_0^1\int_0^1
\varphi\bigl(x(u_1,u_2)\bigr)\dd u_1\dd u_2.
\]

On the boundary segments $u_1=0$ and $u_2=0$,
the vector $x$ is parallel to the segment, so
$x\cdot n_X(x)=0$ except at the corners.
On the other two segments, we have
\[
f(x)x\cdot n_X(x)\dd\sigma_X(x)
=
\begin{cases}
\dd u_2,&u_1=1,\\
\dd u_1,&u_2=1.
\end{cases}
\]
Hence the boundary term is
\[
\int_{\partial X}
\varphi(x)f(x)x\cdot n_X(x)\dd\sigma_X(x)
=
\int_0^1\varphi\bigl(x(1,u_2)\bigr)\dd u_2
+
\int_0^1\varphi\bigl(x(u_1,1)\bigr)\dd u_1.
\]
Combining these terms with the atom at $\mathbf0$ gives
\begin{equation}
\begin{split}
\int_{X_0}\varphi(x)\dd\kappa_f(x)
={}&
\varphi(\mathbf0)
+
\int_0^1\varphi\bigl(x(1,u_2)\bigr)\dd u_2
+
\int_0^1\varphi\bigl(x(u_1,1)\bigr)\dd u_1\\
&-
3\int_0^1\int_0^1
\varphi\bigl(x(u_1,u_2)\bigr)\dd u_1\dd u_2.
\end{split}
\label{eq:two-problem-kappa}
\end{equation}

Since
\[
\Pp[V_{\FI}\geq p]
=
\begin{cases}
1-\int_0^p4v\dd v=1-2p^2,
&0\leq p\leq1/2,\\[2mm]
\int_p^1 4(1-v)\dd v=2(1-p)^2,
&1/2\leq p\leq1,
\end{cases}
\]
the posted-revenue function is calculated as
\[
\rho(p)
=
\begin{cases}
p(1-2p^2),&0\leq p\leq1/2,\\[2mm]
2p(1-p)^2,&1/2\leq p\leq1.
\end{cases}
\]
Its unique maximizer is
\[
p^*=\frac1{\sqrt6},
\qquad
\rho(p^*)=\frac{\sqrt6}{9}.
\]

Define two experiments $q^{(1)},q^{(2)}\in\mathcal E_A$
by
\[
q^{(1)}(a\mid\omega):=\mathbf1\{a=(\omega_1,0)\},
\qquad
q^{(2)}(a\mid\omega):=\mathbf1\{a=(0,\omega_2)\}.
\]
The experiment $q^{(1)}$ reveals $\omega_1$ but gives
no information about $\omega_2$, while $q^{(2)}$ reveals
$\omega_2$ but gives no information about $\omega_1$.
Therefore,
\[
c_B\bigl(x(u_1,u_2),q^{(1)}\bigr)=\frac{u_2}{2},
\qquad
c_B\bigl(x(u_1,u_2),q^{(2)}\bigr)=\frac{u_1}{2}.
\]

Define $\psi:Y\to\R\cup\{-\infty\}$ by
\[
\psi(y):=
\begin{cases}
0,&y\in\{q^{(1)},q^{(2)}\},\\
-1/6,&y=\mathbf0,\\
-\infty,&\text{otherwise}.
\end{cases}
\]
Since $c_B(x,\mathbf0)=0$, the function
\[
\Phi(x):=\inf_{y\in Y}\{c_B(x,y)-\psi(y)\}
\]
satisfies
\[
\Phi\bigl(x(u_1,u_2)\bigr)
=
\frac12\min\left\{u_1,u_2,\frac13\right\}.
\]
By definition, $\Phi$ is $c_B$-concave.

Since $V_{\FI}(x(u_1,u_2))=(u_1+u_2)/2$, we have
\[
B_{p^*}
=
\{x(u_1,u_2):(u_1,u_2)\in[0,1]^2,\ u_1+u_2\geq2p^*\}.
\]
On the segments $u_1=1$ and $u_2=1$, we have
$u_1+u_2\geq1>2p^*$, so both segments are contained
in $B_{p^*}$.
The origin is not in $B_{p^*}$ because $p^*>0$.
Thus \eqref{eq:two-problem-kappa} gives
\[
\begin{aligned}
\int_{B_{p^*}}\Phi(x)\dd\kappa_f(x)
={}&
\int_0^1\Phi\bigl(x(1,u_2)\bigr)\dd u_2
+
\int_0^1\Phi\bigl(x(u_1,1)\bigr)\dd u_1\\
&-
3\int_{\substack{(u_1,u_2)\in[0,1]^2\\
u_1+u_2\geq2p^*}}
\Phi\bigl(x(u_1,u_2)\bigr)\dd u_1\dd u_2\\
={}&
\frac12\left[
2\int_0^1\min\left\{t,\frac13\right\}\dd t
-3\mathcal I
\right],
\end{aligned}
\]
where
\[
\mathcal I
:=
\int_{\substack{(u_1,u_2)\in[0,1]^2\\
u_1+u_2\geq2p^*}}
\min\left\{u_1,u_2,\frac13\right\}
\dd u_1\dd u_2.
\]
The first term in the brackets is
\[
2\int_0^1\min\left\{t,\frac13\right\}\dd t
=
2\left[
\int_0^{1/3}t\dd t
+
\int_{1/3}^1\frac13\dd t
\right]
=
\frac59.
\]

To compute $\mathcal I$, symmetry allows us to integrate
over $u_1\leq u_2$ and multiply by two.
Writing $t=u_1$, the restrictions on $u_2$ are
\[
\max\{t,2p^*-t\}\leq u_2\leq1.
\]
On this region, the integrand is $\min\{t,1/3\}$.
Since $1/3<p^*<1/2$, we obtain
\[
\begin{aligned}
\mathcal I
&=
2\int_0^1
\min\left\{t,\frac13\right\}
\bigl[1-\max\{t,2p^*-t\}\bigr]\dd t\\
&=
2\Bigg[
\int_0^{1/3}t(1-2p^*+t)\dd t
+
\int_{1/3}^{p^*}\frac13(1-2p^*+t)\dd t\\
&\qquad\qquad+
\int_{p^*}^1\frac13(1-t)\dd t
\Bigg]\\
&=
\frac8{81}+\frac{\sqrt6}{27},
\end{aligned}
\]
where the last equality uses $p^*=1/\sqrt6$.
Substituting these values gives
\[
\int_{B_{p^*}}\Phi(x)\dd\kappa_f(x)
=
\frac12\left[
\frac59
-3\left(\frac8{81}+\frac{\sqrt6}{27}\right)
\right]
=
\frac{7-3\sqrt6}{54}
<0.
\]
Thus $\Phi$ violates condition~\eqref{eq:buyer-condition}.
By Theorem~\ref{thm:characterization}, posted pricing
at $p^*$ is not revenue optimal.
Since $p^*$ uniquely maximizes posted-price revenue,
no full-information posted price is revenue optimal.
\end{proof}

\section{Proof of Theorem~\ref{prop:stochastic-condition}}
\label{app:stochastic-proof}

We first establish a one-dimensional bound for menus along paths on which each experiment is relatively more valuable at higher full-information values.

\begin{lemma}[Path bound]
\label{lem:path-bound}
Let $T\subseteq(0,\overline v]$ be Borel and let $\xi:T\to X$ be measurable.
Suppose that
\[
V_{\FI}(\xi(v))=v
\qquad\text{for every }v\in T,
\]
and that, for every $q\in\mathcal E_A$,
\begin{equation}
\frac{V_q(\xi(v))}{v}
\quad\text{is nondecreasing in }v.
\label{eq:path-ratio}
\end{equation}
Then, for every probability distribution $\nu$ on $T$ and every measurable, incentive-compatible, and individually rational mechanism $(\pi,t)$ on $\xi(T)$,
\begin{equation}
\int_T t(\xi(v))\dd\nu(v)
\leq
\max_{\widetilde p\in[0,\overline v]}
\widetilde p\,\nu([\widetilde p,\infty)).
\label{eq:path-revenue-bound}
\end{equation}
\end{lemma}

\begin{proof}
By Lemma~\ref{lem:mechanism-reduction}, we may replace each
assigned experiment with an action-recommendation experiment
without changing payments or violating incentive compatibility
or individual rationality. Write $q(\xi(v))\in\mathcal E_A$
for the experiment assigned to type $\xi(v)$.
The experiment that recommends $a^*(\omega)$ in each state
$\omega$ gives every type the value of full information.
An experiment that always makes the same recommendation has
zero value.

We next show that payments are bounded. Individual rationality
gives, for every $v\in T$,
\[
t(\xi(v))
\leq V_{q(\xi(v))}(\xi(v))
\leq v
\leq \overline v.
\]
For a lower bound, fix $v_0\in T$. Incentive compatibility
requires type $\xi(v_0)$ to weakly prefer her assigned contract
to the contract assigned to type $\xi(v)$. Rearranging this
constraint gives
\[
t(\xi(v))
\geq
t(\xi(v_0))
+V_{q(\xi(v))}(\xi(v_0))
-V_{q(\xi(v_0))}(\xi(v_0))
\geq t(\xi(v_0))-v_0.
\]
The last inequality follows because experiment values are
nonnegative and the value of full information for type
$\xi(v_0)$ is $v_0$.

Let $v_1,v_2,\ldots$ be independent draws from $\nu$, and let
$\nu_n:=n^{-1}\sum_{i=1}^n\delta_{v_i}$ be the empirical
distribution of the first $n$ draws. For a fixed realization
of these draws, restrict the mechanism to the sampled types
$\xi(v_1),\ldots,\xi(v_n)$. This restriction preserves incentive
compatibility and individual rationality.

Consider the finite set of alternatives consisting of the
experiments assigned to the sampled types, the no-information
experiment, and the full-information experiment. The last experiment plays the role of the grand alternative in
\citet[Proposition~1]{haghpanah2021bundling}. For each alternative
$q$, condition~\eqref{eq:path-ratio} says that its value relative
to the grand alternative, $V_q(\xi(v))/v$, is nondecreasing in
$v$. Their result therefore implies that the expected payment
under the restricted mechanism is at most the revenue from an
optimal posted price for full information under $\nu_n$:
\begin{equation}
\frac1n\sum_{i=1}^n t(\xi(v_i))
\leq
\max_{\widetilde p\in[0,\overline v]}
\widetilde p\,\nu_n([\widetilde p,\infty)).
\label{eq:empirical-path-bound}
\end{equation}

Since payments are bounded, the strong law of large numbers
implies that the left-hand side converges almost surely to
$\int_T t(\xi(v))\dd\nu(v)$. On the right-hand side, the
Glivenko-Cantelli theorem gives
\[
\sup_{\widetilde p\in[0,\overline v]}
\left|\nu_n([\widetilde p,\infty))
      -\nu([\widetilde p,\infty))\right|
\longrightarrow0
\quad\text{almost surely}.
\]
Because prices are bounded by $\overline v$, the posted-price
revenue functions also converge uniformly on $[0,\overline v]$.
Their maxima therefore converge to the maximum posted-price
revenue under $\nu$. Taking limits in
\eqref{eq:empirical-path-bound} gives
\eqref{eq:path-revenue-bound}.
\end{proof}

\begin{proof}[Proof of Theorem~\ref{prop:stochastic-condition}]
Put $v:=V_{\FI}(x)$ and $\widehat x:=x/v$ on $\{v>0\}$.
If $v=0$, then $V_\pi(x)=0$ for every experiment $\pi$, so individual rationality implies $t(x)\leq0$.
Let $\gamma:=\Pp[v>0]$.
If $\gamma=0$, then every feasible mechanism has expected payment at most zero, while every $p\in\mathcal P^*$ earns zero, so the result is immediate.
Hence suppose that $\gamma>0$, and let $\nu$ denote the conditional law of $v$ given $v>0$.
Some $\widetilde p>0$ then yields positive posted-price revenue.
Therefore every $p\in\mathcal P^*$ satisfies $0<p\leq\overline v$.
For every $\widetilde p>0$,
\[
\rho(\widetilde p)
=\gamma\widetilde p\,\nu([\widetilde p,\infty)).
\]
Hence every $p\in\mathcal P^*$ also maximizes $\widetilde p\,\nu([\widetilde p,\infty))$ over $\widetilde p\in[0,\overline v]$ under the conditional law $\nu$.
Fix $p\in\mathcal P^*$.

Use the common version of the conditional distribution specified in
Theorem~\ref{prop:stochastic-condition}, and let
$\mathcal V_+:=\operatorname{supp}(v)\cap(0,\infty)$.
Under the conditional law given $v>0$, condition~\eqref{eq:conditional-fosd}, applied to $\mathbf 1_U$ for each Borel upper set $U\subseteq\R_+^{|\Omega|\times |A|}$, implies that $\hat v\mapsto\Pp[\widehat x\in U\mid v=\hat v]$ is nonincreasing on $\mathcal V_+$.
Thus $\widehat x$ is stochastically nonincreasing in $v$. The bounded vector
$Z$ with coordinates $Z_{\omega a}:=(1+\widehat x_{\omega a})^{-1}$
is therefore stochastically nondecreasing in $v$, since this transformation reverses the coordinatewise order.
Applying the monotone-coupling lemma of \citet[Lemma~4]{haghpanah2021bundling} to $(Z,v)$ gives a representation on a suitable probability space that preserves the joint law of $(Z,v)$ conditional on $v>0$. In this representation, an auxiliary random variable $\eta$ has law $\Lambda$ and is independent of $v\sim\nu$. The jointly Borel map $(\eta,v)\mapsto Z_\eta(v)$ satisfies $Z=Z_\eta(v)$ almost surely and is coordinatewise nondecreasing in $v$ on $\mathcal V_+$ for $\Lambda$-almost every $\eta$.
Let $D_\eta:=\{v\in\mathcal V_+: Z_\eta(v)\in(0,1]^{|\Omega|\times|A|}\}$.
For $v\in D_\eta$, define $\widehat x_\eta(v)$ by applying $z\mapsto z^{-1}-1$
to each coordinate of $Z_\eta(v)$. Then
\begin{equation}
\widehat x=\widehat x_\eta(v)\quad\text{almost surely},
\qquad
\widehat x_\eta(v_2)\leq\widehat x_\eta(v_1)
\quad\text{whenever }v_1<v_2,
\label{eq:monotone-coupling}
\end{equation}
for $\Lambda$-almost every $\eta$ and all $v_1,v_2\in D_\eta$.
For each $\eta$, define the Borel set
\[
T_\eta
:=
\left\{
v\in D_\eta:
v\widehat x_\eta(v)\in X
\text{ and }
V_{\FI}(\widehat x_\eta(v))=1
\right\}.
\]
In the original positive-value law, $v\widehat x=x\in X$ and
$V_{\FI}(\widehat x)=1$ almost surely. The joint-law identity and
Tonelli's theorem therefore give
\[
\int \nu(\mathcal V_+\setminus T_\eta)\dd\Lambda(\eta)=0.
\]
Consequently, $\nu(T_\eta)=1$ for $\Lambda$-almost every $\eta$.
Fix such an $\eta$ and define $\xi_\eta(v):=v\widehat x_\eta(v)$ on $T_\eta$.
Then $V_{\FI}(\xi_\eta(v))=v$.
Moreover, for every $q\in\mathcal E_A$,
\begin{align}
\frac{V_q(\xi_\eta(v))}{v}
&=V_q(\widehat x_\eta(v))
\notag\\
&=1-
\sum_{a\in A}\min_{a'\in A}
\sum_{\omega\in\Omega}
q(a\mid\omega)\widehat x_{\eta,\omega a'}(v).
\label{eq:relative-value-on-path}
\end{align}
The last sum is nondecreasing in $\widehat x_\eta(v)$.
It follows from \eqref{eq:monotone-coupling} that $V_q(\xi_\eta(v))/v$ is nondecreasing in $v$.

Now take any measurable incentive-compatible and individually rational mechanism on $X$.
Its restriction to an $\eta$-path remains incentive compatible and individually rational, because removing reports only relaxes the incentive constraints.
Since $\eta$ and $v$ are independent, the distribution of $v$ on almost every path is $\nu$.
Lemma~\ref{lem:path-bound} therefore gives
\[
\int_{T_\eta}t(\xi_\eta(v))\dd\nu(v)
\leq
p\,\nu([p,\infty))
\]
for $\Lambda$-almost every $\eta$.
Payments are bounded by individual rationality and the incentive constraint
of any fixed report, as in Lemma~\ref{lem:path-bound}.
Thus Fubini's theorem and the coupling identity give
\[
\E[t(x)\mid v>0]
=
\int\left[\int_{T_\eta}t\bigl(v\widehat x_\eta(v)\bigr)\dd\nu(v)\right]
\dd\Lambda(\eta)
\leq p\,\nu([p,\infty)).
\]
Using $t(x)\leq0$ on $\{v=0\}$ then yields
\[
\E[t(x)]
\leq
\gamma p\,\nu([p,\infty))
=
\rho(p).
\]
Posted pricing at price $p$ attains $\rho(p)$.
Since $p\in\mathcal P^*$ was arbitrary, the result follows.
\end{proof}

\section{Proof of Proposition~\ref{prop:igfr-binary-matching}}
\label{app:igfr-binary-matching}

\begin{proof}[Proof of Proposition~\ref{prop:igfr-binary-matching}]
Let $x(u_0,u_1)$ denote the loss vector induced by type
$(u_0,u_1)$ in Example~\ref{ex:igfr-binary-matching}.
Since each state has prior probability $1/2$,
\eqref{eq:regret-type} gives
\[
x(u_0,u_1)_{0,1}=\frac{u_0}{2},
\qquad
x(u_0,u_1)_{1,0}=\frac{u_1}{2},
\]
with all other coordinates equal to zero.
Let $U_{(1)}:=\min\{u_0,u_1\}$ and
$U_{(2)}:=\max\{u_0,u_1\}$ be the two order statistics.
By \eqref{eq:full-information-value}, we have
\[
V_{\FI}(x(u_0,u_1))
=
\min\left\{\frac{u_1}{2},\frac{u_0}{2}\right\}
=
\frac{U_{(1)}}{2}.
\]
On $\{U_{(1)}>0\}$, define $R:=U_{(2)}/U_{(1)}$.
Conditional on $U_{(1)}=m_1$ and $U_{(2)}=m_2$ with
$0<m_1<m_2$, the pair $(u_0,u_1)$ is equally likely to
be $(m_1,m_2)$ or $(m_2,m_1)$ by symmetry.
Under this conditioning, the $(0,1)$- and $(1,0)$-coordinates
of the normalized loss vector $x/V_{\FI}(x)$ are therefore
$(1,m_2/m_1)$ or $(m_2/m_1,1)$, each with probability $1/2$.

We next derive the conditional distribution of $R$ given
$U_{(1)}=m_1$. Let $\overline G:=1-G$.
Since $u_0$ and $u_1$ are independent and both have density $g$,
each of the two orderings contributes $g(m_1)g(m_2)$ to the
joint density of $(U_{(1)},U_{(2)})$ at $(m_1,m_2)$, where
$\underline u<m_1<m_2<\overline u$.
Integrating the joint density over $m_2$ gives the marginal
density of $U_{(1)}$ at $m_1$,
\[
\int_{m_1}^{\overline u}2g(m_1)g(m_2)\dd m_2
=
2g(m_1)\overline G(m_1).
\]
Thus, conditional on $U_{(1)}=m_1$, the density of $U_{(2)}$
at $m_2\in(m_1,\overline u)$ is $g(m_2)/\overline G(m_1)$.

Given $U_{(1)}=m_1$, we have $R=U_{(2)}/m_1$.
Hence, for $r\geq1$ and $m_1\in(\underline u,\overline u)$,
\begin{equation}
\Pp[R\geq r\mid U_{(1)}=m_1]
=
\Pp[U_{(2)}\geq rm_1\mid U_{(1)}=m_1]
=
\frac{\overline G(rm_1)}{\overline G(m_1)}.
\label{eq:conditional-ratio-tail}
\end{equation}
The tail probability is zero when $rm_1\geq\overline u$.
For each fixed $r\geq1$, wherever $rm_1<\overline u$,
\[
\frac{\dd}{\dd m_1}
\log\frac{\overline G(rm_1)}{\overline G(m_1)}
=
-r\frac{g(rm_1)}{\overline G(rm_1)}
+
\frac{g(m_1)}{\overline G(m_1)}
=
\frac{\operatorname{GFR}_G(m_1)-\operatorname{GFR}_G(rm_1)}
{m_1}
\leq0,
\]
where the inequality follows from \eqref{eq:igfr}
and $rm_1\geq m_1$. Thus, for each fixed $r\geq1$, the conditional tail probability
in \eqref{eq:conditional-ratio-tail} is nonincreasing in $m_1$
on $(\underline u,\overline u)$. It is zero whenever
$rm_1\geq\overline u$.

To verify \eqref{eq:conditional-fosd} on the entire positive
support of $V_{\FI}(x)$, we extend the conditional law of $R$
to $m_1=\overline u$ and, if $\underline u>0$, to
$m_1=\underline u$. If $U_{(1)}=\overline u$, then
$U_{(2)}=\overline u$ as well, so the conditional law at
the upper endpoint is concentrated at $R=1$. Since $R\geq1$
under every interior conditional law, the stochastic ordering
extends to the upper endpoint.

If $\underline u>0$, we take the conditional law at
$m_1=\underline u$ to be the law of $U/\underline u$, where
$U\sim G$. Since $G$ is absolutely continuous and has lower
endpoint $\underline u$, we have $G(\underline u)=0$. Thus,
for every $r\geq1$,
\[
\Pp[U/\underline u\geq r]
=
\overline G(r\underline u)
=
\lim_{m_1\downarrow\underline u}
\frac{\overline G(rm_1)}{\overline G(m_1)}.
\]
The tail at the lower endpoint is therefore at least as large
as the corresponding tail at every interior $m_1$, so the
stochastic ordering extends to this endpoint as well.
If $\underline u=0$, the lower endpoint corresponds to
$V_{\FI}(x)=0$ and lies outside the domain of
\eqref{eq:conditional-fosd}.

With these endpoint choices, the conditional law of $R$ given
$U_{(1)}=m_1$ is nonincreasing in $m_1$ in the first-order
stochastic order throughout $[\underline u,\overline u]\cap(0,\infty)$.
For each such $m_1$, draw $R$ from this conditional law and assign
the $(0,1)$- and $(1,0)$-coordinates of the normalized loss vector
to $(1,R)$ or $(R,1)$, each with probability $1/2$ conditional
on $R$. Set all other coordinates to zero. This construction
specifies the conditional distribution
of the normalized loss vector given $V_{\FI}(x)=m_1/2$.

For $a,b\geq0$, let $z(a,b)\in\R_+^{|\Omega|\times |A|}$ denote the vector whose
$(0,1)$- and $(1,0)$-coordinates are $a$ and $b$, respectively,
and whose other coordinates are zero. Fix any bounded Borel
measurable coordinatewise nondecreasing function
$\phi:\R_+^{|\Omega|\times |A|}\to\R$, and define
\[
h_\phi(r):=
\frac12\bigl[\phi(z(1,r))+\phi(z(r,1))\bigr],
\qquad r\geq1.
\]
Note that $h_\phi$ is nondecreasing.

Conditional on $U_{(1)}=m_1$ and $R=r$, the normalized loss
vector is $z(1,r)$ or $z(r,1)$, each with probability $1/2$.
Since $V_{\FI}(x)=U_{(1)}/2$, it follows that
\[
\E\!\left[
\phi\!\left(\frac{x}{V_{\FI}(x)}\right)
\,\middle|\,
V_{\FI}(x)=\frac{m_1}{2}
\right]
=
\E[h_\phi(R)\mid U_{(1)}=m_1].
\]
The conditional law of $R$ is nonincreasing in $m_1$ in the
first-order stochastic order. Since $h_\phi$ is bounded and
nondecreasing, the right-hand side is therefore nonincreasing
in $m_1$ on $[\underline u,\overline u]\cap(0,\infty)$.
This verifies \eqref{eq:conditional-fosd}, so
Theorem~\ref{prop:stochastic-condition} applies.
\end{proof}

\bibliographystyle{plainnat}
\bibliography{Reference}

\end{document}